# The Transition Metal Oxide Nanogenerator Landscape: Materials, Mechanisms, and Applications

Smita Chaturvedi[1],* Shivshankar Jokare[2] and Shruti Kharadkar[3]

[1]Department of Physics, Nayanta University, Pune, India

[2]Department of Physics, Savitribai Phule Pune University, Pune

[3]Interdisciplinary School of Science, Savitribai Phule Pune University, Pune

*E-mail: smita.chaturvedi24@gmail.com

## Abstract

Transition metal oxides (TMOs) have emerged as a pivotal class of functional materials for mechanical energy harvesting, owing to their exceptional electromechanical properties, tunable surface chemistry, high dielectric permittivity, and compatibility with flexible substrate fabrication. This review provides a comprehensive analysis of TMO-based piezoelectric (PENGs) and triboelectric nanogenerators (TENGs), covering an expanded spectrum of materials including $TiO_2$, ZnO, $BaTiO_3$, $Fe_2O_3$/$Fe_3O_4$, $MnO_2$, $SnO_2$, $Zn_3V_2O_8$, $WO_3$, $CoFe_2O_4@BaTiO_3$, $SrTiO_3$, BNT, CBTO, $BiFeO_3$, $V_2O_5$, NiO/NiO-CuO, and double perovskites among others. Critically, the review is organized to first unify the cross-cutting materials engineering strategies nanostructure control, surface functionalization, polymer composites, and domain engineering that underpin performance across all TMO systems, before discussing individual materials. Representative working mechanisms, key performance metrics, and emerging application demonstrations spanning wearable health monitoring, self-powered sensing, drug delivery, corrosion protection, and luminescent devices are reviewed. Comprehensive comparative tables covering materials parameters, device performance, synthesis routes, durability, and figures of merit for all discussed TMO systems are presented to serve as a design reference. Challenges and future research directions, including humidity stability, scalable manufacturing, biocompatibility, and machine-learning-guided materials discovery, are assessed.

**Graphical Abstract**

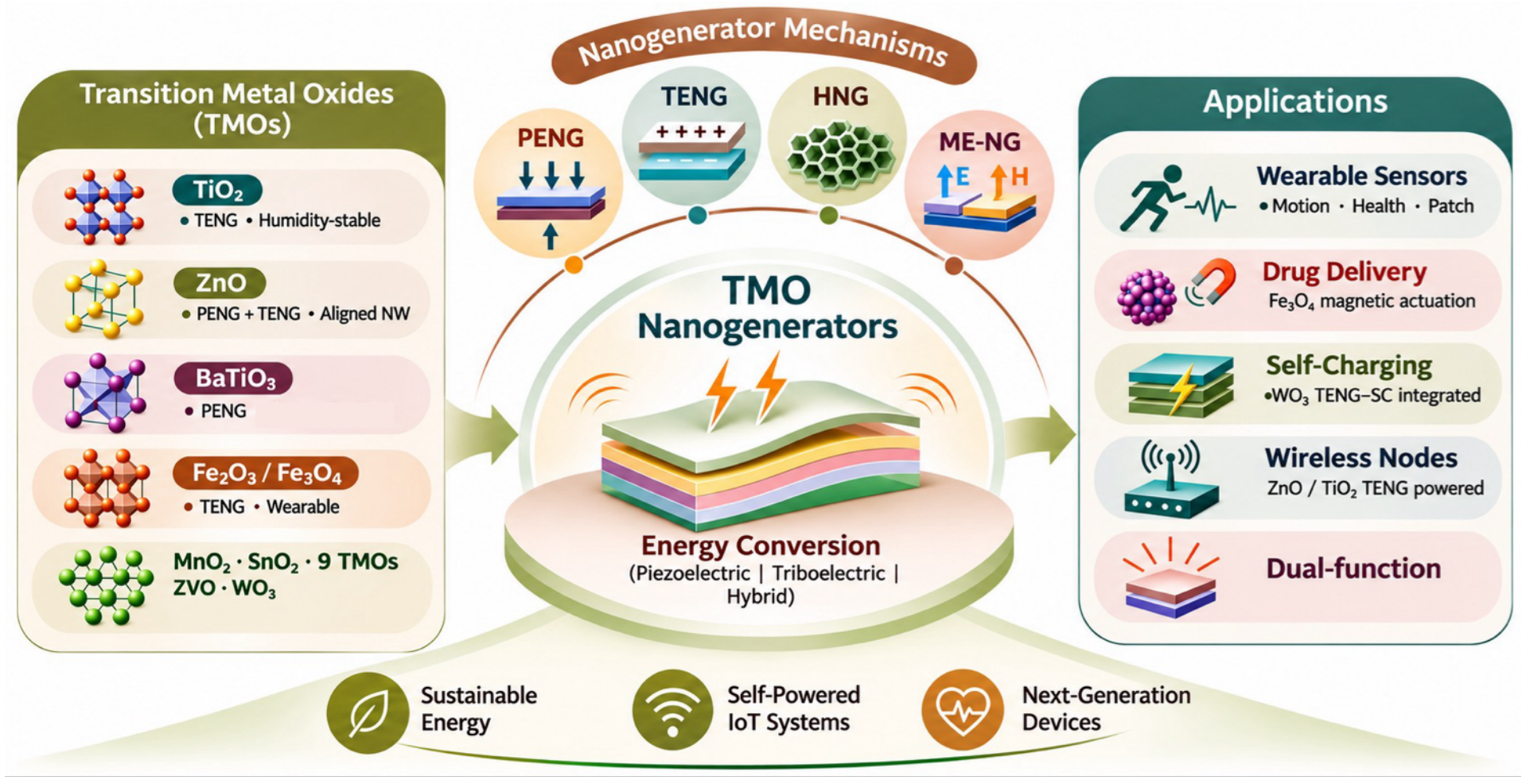

*Transition metal oxides ($TiO_2$, ZnO, $BaTiO_3$, $Fe_2O_3$/$Fe_3O_4$, $MnO_2$, $SnO_2$, $WO_3$ and others) convert mechanical, thermal and magnetic inputs into electrical energy through piezoelectric (PENG), triboelectric (TENG), hybrid (HNG) and magnetoelectric (ME-NG) mechanisms. This nanogenerators power wearable sensors, self-charging systems, wireless nodes and drug-delivery platforms, supporting self-powered IoT and next-generation devices.*

# 1. Introduction

The proliferation of Internet-of-Things (IoT) devices, wearable health-monitoring systems, and implantable biomedical electronics has created an urgent demand for miniaturized, self-sustaining power sources that do not rely on conventional electrochemical batteries. Batteries impose fundamental constraints limited-service lifetime, chemical hazards, and maintenance requirements that are incompatible with the vision of perpetually operational, autonomous microsystems. Mechanical energy available in the ambient environment human motion, vibration, wind, and ocean waves represents an inexhaustible reservoir, and its direct conversion into electrical power via nanoscale electromechanical transducers offers a compelling, battery-free solution. [1-3]

Piezoelectric nanogenerators (PENGs), first demonstrated by Wang and Song in 2006 using ZnO nanowire arrays, exploit the piezoelectric effect to convert mechanical strain into electrical charge [1]. Triboelectric nanogenerators (TENGs), introduced in 2012, operate through the coupling of contact electrification and electrostatic induction, generating large open-circuit voltages from low-frequency motions [3]. Both device families share a key advantage: they harvest ambient kinetic energy without any fuel, and their output scales with the mechanical input frequency and amplitude. Hybrid nanogenerators (HNGs) have further extended performance by combining piezoelectric and triboelectric elements within a single architecture [1-7].

Among the materials explored for PENGs and TENGs, transition metal oxides (TMOs) occupy a privileged position. Their d-electron-derived properties non-centrosymmetric crystal structures, high dielectric permittivity, surface hydroxyl chemistry, and chemical stability make them broadly applicable across both device families. Yet a comprehensive treatment of the TMO landscape, covering multiple material systems within a unified structure-property-application framework, remains absent from the literature. This review addresses that gap by first establishing the cross-cutting materials engineering strategies applicable to all TMO-based nanogenerators (Section 3), then systematically reviewing $TiO_2$ (Section 4), ZnO (Section 5), iron oxide (Section 6), and other TMOs (Section 7). A comparative table with verified materials parameters and device metrics is presented in Section 8, followed by a discussion of challenges and future directions in Section 9. [7-10]

# 2. Fundamental Principles

## 2.1. Piezoelectric Nanogenerators

Piezoelectric nanogenerators convert mechanical deformation directly into electrical energy through the piezoelectric effect a property intrinsic to non-centrosymmetric crystal structures. Before examining specific TMO systems, it is essential to understand the governing constitutive relations and the material parameters that most strongly determine PENG output performance.

The piezoelectric effect is governed by the constitutive relations

$$D = dT + \varepsilon^E E \text{ and } S = s^E T + d^T E, \qquad (1)$$

where $D$ is the dielectric displacement, $T$ the mechanical stress tensor, $S$ the strain tensor, $E$ the electric field, $d$ the piezoelectric strain coefficient matrix, $\varepsilon^E$ the permittivity at constant strain, and $s^E$ the elastic compliance at constant field. For a PENG operating in the $d_{33}$ mode, the open-circuit voltage is

$$Voc = d_{33} \times F/(\varepsilon_0 \varepsilon_r A), \qquad (2)$$

where $F$ is the applied force and $A$ the electrode area.

The short-circuit current is

$$Isc = d_{33} \times (dF/dt)/(1 + j\omega\tau), \qquad (3)$$

where $\tau = RC$ is the device time constant.

Large $d_{33}$ values (ZnO: 12.4 pC/N; $BaTiO_3$: ~190 pC/N) and high electromechanical coupling factors are the primary materials selection criteria for PENGs [11]. Nanostructuring is advantageous because nanostructures sustain larger strains before fracture, enabling higher output at modest, applied forces. [1,7,8,11]

A PENG device typically comprises a piezoelectric active layer sandwiched between metal electrodes on a flexible substrate (PET, PDMS, PI). For ferroelectric materials such as $BaTiO_3$, poling alignment of ferroelectric domains by a DC electric field above the Curie temperature is essential to achieve macroscopic piezoelectric response. Output power is maximized at an external resistance $Ropt = 1/(\omega Cdevice)$, where Cdevice is the device capacitance. Figure 1 (right panel, red/orange) illustrates the four-step press-release working cycle of a PENG: in the compressed state, strain polarises the piezoelectric layer and accumulates bound charges at the electrodes; on releasing, the restoring polarisation reverses the current direction, producing an AC electrical output. [7,12,13]

Representative early PENG demonstrations span a wide range of materials and geometries. PZT nanofibers [14] and buckled PZT ribbons [15] achieved mechanical energy harvesting from flexible substrates; PZT thin films on plastic [16] broadened form-factor options. ZnO nanowires driven by ultrasonic waves [17] and body motion (muscle movement) [18] confirmed versatile excitation routes. Stretchable piezo-pyroelectric hybrid concepts [19] extended the design space to simultaneous mechanical and thermal energy harvesting. Reviews of vibration-based piezoelectric harvesting [20] contextualize these advances within the broader energy-harvesting landscape from which TMO-specific nanogenerators draw. [14-20]

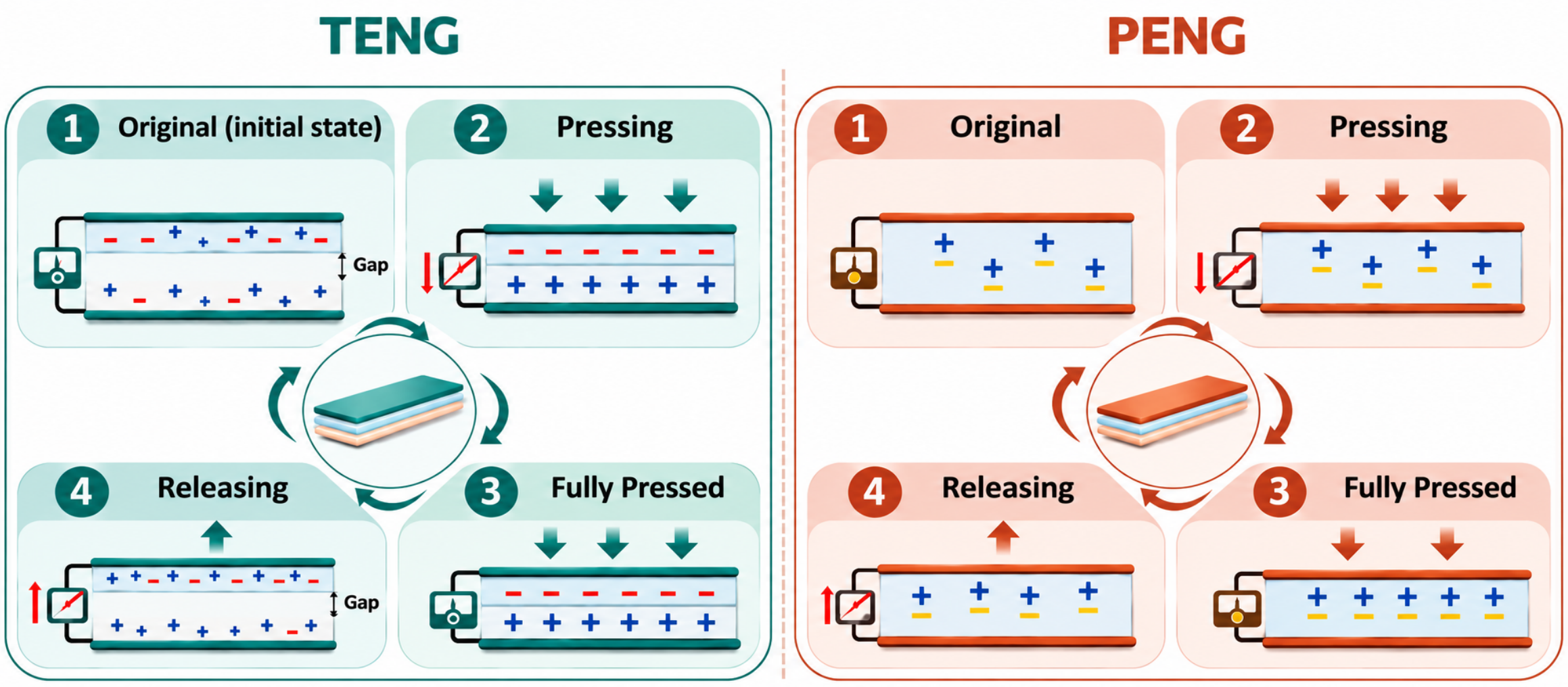

**Figure 1.** Working mechanism of triboelectric nanogenerators (TENG, left, teal) and piezoelectric nanogenerators (PENG, right, red/orange) in vertical contact-separation mode. For TENG: step 1 initial (released) state with zero charge separation; step 2 pressing, contact electrification generates surface charges (positive on upper tribolayer, negative on lower); step 3 fully pressed equilibrium; step 4 releasing, electrostatic induction drives current through external circuit. For PENG: step 1 relaxed state; step 2 compressive load polarises the piezoelectric layer, accumulating bound charges; step 3 fully pressed; step 4 releasing restores polarisation and reverses current direction. Each step shows the charge distribution (+ and −) and instantaneous current direction.

## 2.2. Triboelectric Nanogenerators

Triboelectric nanogenerators exploit the combination of contact electrification and electrostatic induction to convert mechanical motion into electricity. Unlike PENGs, TENGs do not require an intrinsically piezoelectric material instead, they rely on triboelectric charge accumulated at the interface of two dissimilar materials upon contact and separation. Understanding the governing physics, operating modes, and the role of surface chemistry is essential for designing effective TMO-based TENGs.

The open-circuit voltage of a contact-separation TENG is

$$Voc = \sigma x(t)/\varepsilon_0 \times [d_0/\varepsilon_{r1} + d/\varepsilon_{r2} + x(t)]^{-1} \tag{4}$$

where $\sigma$ is the surface charge density generated by contact electrification, $x(t)$ the separation distance between the two tribo-layers, and $d_0$, $d$ the dielectric film thicknesses. The Maxwell displacement current $ID = \varepsilon_0 \partial E/\partial t + \partial P/\partial t$ underpins the energy conversion [2,21]. TENGs operate in four fundamental modes: vertical contact-separation, lateral sliding, single-electrode, and freestanding, each suited to different mechanical motion geometries [10]. TMO surfaces fall in an intermediate position in the triboelectric series and can be tuned by surface functionalization (hydroxylation, fluorination, MOF coating) to shift their triboelectric polarity. Figure 1 (left panel, teal) illustrates the four-step vertical contact-separation working cycle of a TENG, which is the most widely implemented mode in the TMO nanogenerator literature reviewed here. [2,3,21-24]

The TENG literature has expanded to encompass a broad range of configurations and performance-enhancement strategies. Rotating disk [25], flag-type wind [26], and cover-sheet body-motion [27] TENGs extended mechanical input modes. Multilayered electret films [28] and charge-excitation circuits [29] boosted output density. Wearable self-charging textiles [30], all-in-one wearable systems [31], and self-powered auditory sensors [32] demonstrated integration into consumer electronics. Theoretical unification models [33] and nanoscale triboelectric effect analyses [34] consolidated design principles. DC patterned-electrode operation [35], charge-pumping approaches [36], and longitudinal charge-path engineering [37] advanced charge density limits. Molecular surface functionalization [38], stretchable self-healing conductors [39], direct-current rotating-disk designs [40], and electric-eel-skin-inspired elastomers [41] represent the state of the art in TENG materials engineering. [25-41]

## 2.3. Hybrid Nanogenerators

Neither PENGs nor TENGs are optimal across all operating conditions: PENGs excel at high-frequency, small-amplitude vibrations but produce modest voltage, while TENGs deliver large voltages from low-frequency contact motions but suffer from high internal impedance. Hybrid nanogenerators were conceived to transcend these individual limitations by integrating both conversion mechanisms within a single device, thereby broadening the range of harvestable mechanical inputs.

Hybrid nanogenerators (HNGs) combine PENG and TENG elements within a single architecture, harvesting energy from the same mechanical input via two parallel pathways. The total output satisfies $Ptotal = PPENG + PTENG + Pcross$, where $Pcross$ arises from coupling between the piezoelectric polarization field and the triboelectric electrostatic field. Mechano-magnetic coupling has also been demonstrated for hybrid magneto-piezo-tribo devices, extending sensitivity to magnetic field variations and enabling entirely new categories of self-powered sensors. Representative device cross-sections for both PENG and TENG architectures, along with two hybrid configurations, are depicted in Figure 2. [4,5,42]

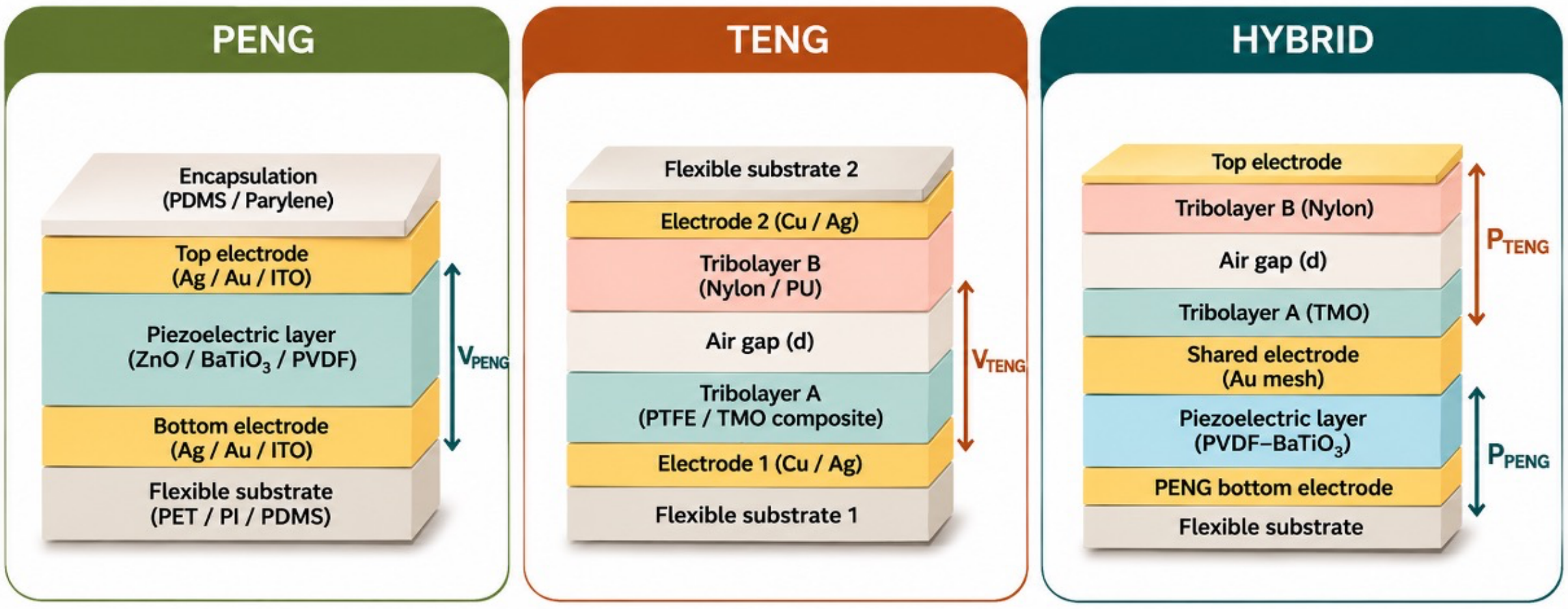

**Figure 2.** Layer-by-layer device cross-sections for the three principal nanogenerator architectures. (Left) PENG: flexible substrate (PET/PI/PDMS) / bottom electrode (Ag/Au/ITO) / piezoelectric active layer (ZnO, $BaTiO_3$, or PVDF composite) / top electrode (Ag/Au/ITO) / encapsulation (PDMS/Parylene); output voltage VPENG arises across the electrode pair under compressive stress. (Centre) TENG: flexible substrate 1 / electrode 1 (Cu/Ag) / tribolayer A (PTFE or TMO composite) / air gap d / tribolayer B (Nylon/PU) / electrode 2 (Cu/Ag) / flexible substrate 2; output voltage VTENG is determined by gap separation and surface charge density. (Right) Hybrid PENG-TENG (HNG): the piezoelectric stack (PVDF-$BaTiO_3$ / shared Au-mesh electrode / PENG bottom electrode) harvests the PENG component PPENG, while the triboelectric stack (tribolayer A-TMO / air gap / tribolayer B-Nylon / top electrode) simultaneously harvests PTENG from the same mechanical input. All material labels refer to representative choices from the TMO systems reviewed in this work. Adapted from references [4,5].

## 3. Cross-Cutting Materials Engineering Strategies

Before examining individual TMO systems, it is instructive to survey the materials engineering strategies that have proved effective across multiple TMO nanogenerators. These cross-cutting approaches nanostructure morphology control, surface functionalization, polymer-oxide composites, and domain engineering determine the magnitude of piezoelectric coupling, the triboelectric surface charge density, the mechanical durability, and the environmental stability of any TMO-based device. Understanding them at the outset provides a unifying design framework that the subsequent material-specific sections will repeatedly invoke. Figure 3 illustrates the crystal structures and space group symmetry of the principal TMO systems reviewed, providing the structural reference that underpins the materials discussion throughout Sections 4-7.

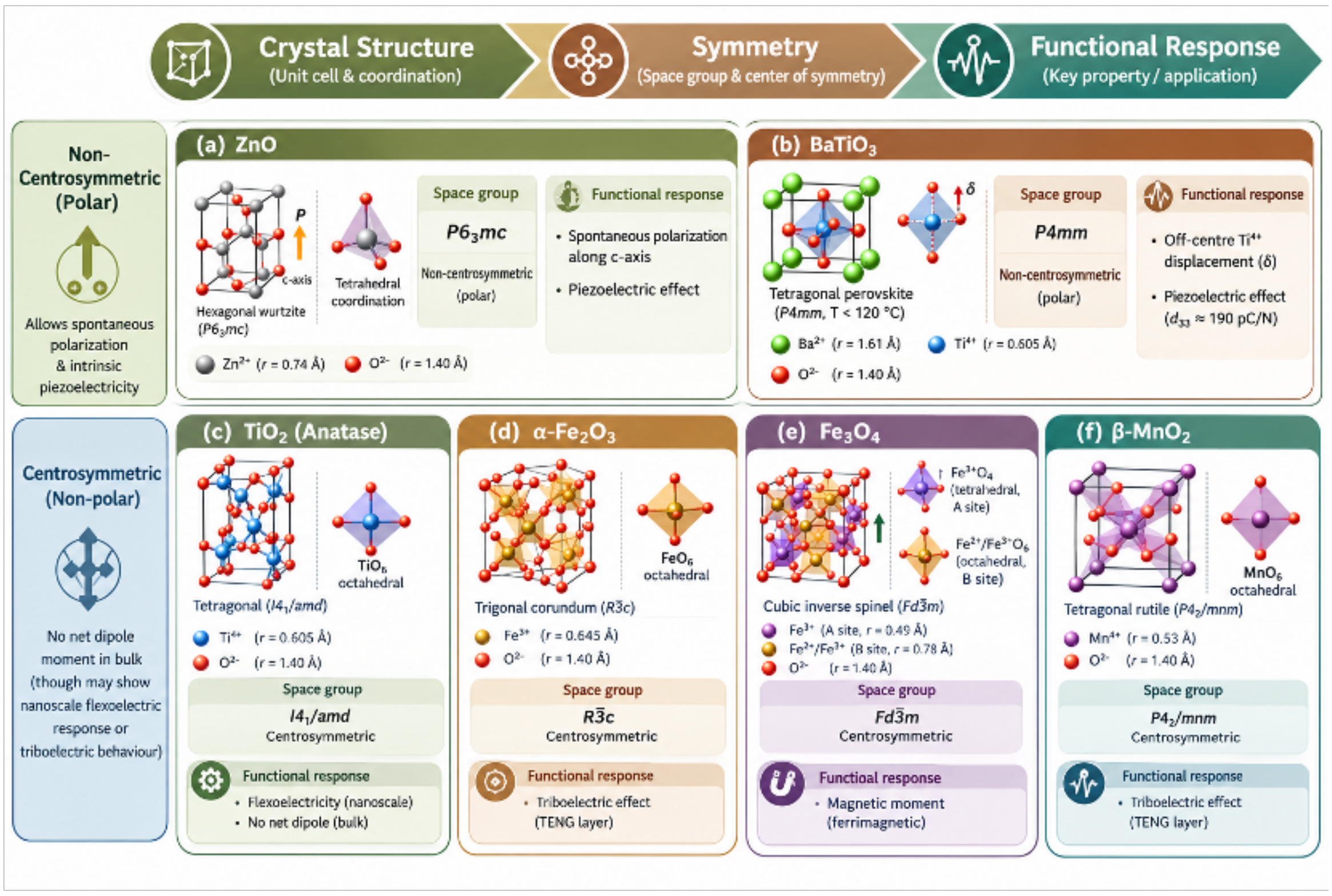

**Figure 3.** Crystal structures and space group symmetry of the principal TMO materials reviewed. (a) ZnO: hexagonal wurtzite ($P6_3mc$), showing the tetrahedral coordination of $Zn^{2+}$ (grey) and $O^{2-}$ (red) and the spontaneous polarization P along the c-axis. (b) $BaTiO_3$: tetragonal perovskite (P4mm below 120 °C), with the off-centre $Ti^{4+}$ displacement ($\delta$) in the oxygen octahedron responsible for $d_{33}$ ≈ 190 pC/N. (c) Anatase $TiO_2$: tetragonal ($I4_1/amd$), centrosymmetric no net dipole moment in the bulk; nano-scale piezo-response is flexoelectric only. (d) $\alpha$-$Fe_2O_3$: trigonal corundum ($R\bar{3}c$), centrosymmetric; used as TENG triboelectric layer. (e) $Fe_3O_4$: cubic inverse spinel ($Fd\bar{3}m$), centrosymmetric; magnetic moment shown as M. (f) $\beta$-$MnO_2$: tetragonal rutile ($P4_2/mnm$), centrosymmetric. All structures are shown at the unit-cell level with ionic radii to scale.

### 3.1. Nanostructure Morphology Control

Nanostructure morphology profoundly governs both piezoelectric coupling efficiency and triboelectric contact area two of the most important performance determinants in nanogenerators. At the nanoscale, surface-to-volume ratio, aspect ratio, crystallographic orientation, and defect density all differ markedly from their bulk counterparts, creating engineering levers that are unavailable in conventional macroscopic devices.

For PENGs, one-dimensional nanostructures (nanowires, nanorods) with high aspect ratios and c-axis alignment along the strain direction deliver the highest effective $d_{33}$ because mechanical stress is applied along the polar axis of the crystal.

ZnO nanowire arrays grown by hydrothermal methods achieve c-axis orientation with rocking-curve FWHM $< 1°$, yielding $d_{33}$ values of 20-40 pC/N compared to 12.4 pC/N for bulk ZnO [1,43]. For TENGs, hierarchical and nanostructured surfaces (nanoflowers, nanotextured films) dramatically increase the real contact area during triboelectric contact, raising the surface charge density by 3-5× relative to flat films [44,45]. The choice between these morphological extremes 1D for PENG, hierarchical for TENG represents the primary design trade-off when targeting a specific energy-conversion mode. [1,43-47]

Electrospinning, hydrothermal growth, anodization, chemical vapor deposition (CVD), and sol-gel methods each offer specific morphological outcomes. Electrospinning produces TMO/polymer fiber mats with random fiber orientation but very high surface area, well-suited to TENG and flexible composite PENG applications. Hydrothermal growth produces oriented nanowire arrays directly on conductive substrates without binders, essential for pure-phase PENG operation. Anodization of Ti metal foil produces self-ordered $TiO_2$ nanotube arrays of precisely controlled length (1-100 μm) and diameter (30-200 nm), providing a platform for molecular surface functionalization [43,44,48].

## 3.2. Surface Functionalization

Surface chemistry is arguably the most powerful lever for tuning TMO triboelectric performance. The native TMO surface is typically hydroxyl-terminated, placing it in an intermediate position in the triboelectric series. Strategic functionalization can shift the surface polarity, enhance charge retention, repel water, or introduce molecular charge-storage sites all without altering the underlying crystal structure or mechanical properties.

Atomic layer deposition (ALD) of nanometric TiOx, $Al_2O_3$, or $SiO_2$ barrier layers (5-10 nm) conformally coats PTFE or TMO surfaces, blocking water chemisorption that would otherwise dissipate surface charges in humid environments [49]. ALD-TiOx passivation reduces the Voc loss rate from ~35%/hr to ~12%/hr at 99% relative humidity a critical advance for field-deployable devices [49]. Superhydrophobic surface coatings (water contact angle $> 150°$) repel water from the triboelectric interface; a simple spray-on hydrophobic coating, for example, reaches contact angles above 160° and keeps impacting water drops in the Cassie-Baxter state [50]. At the molecular scale, polyoxometalate (POM) cluster anchoring on $TiO_2$ nanotube arrays provides a dense ensemble of negative surface charges that amplify contact electrification against a PTFE counter-electrode, raising Voc by > 2× [48]. Metal-organic framework (MOF) growth on ZnO nanoparticles the ZnO@MOP architecture concomitantly encapsulates the piezoelectric core to reduce dielectric screening and presents outer MOF surfaces with high triboelectric charge density, delivering a synergistic 12× power enhancement [38,48-52].

## 3.3. Polymer-TMO Composite Design

The intrinsic brittleness and rigidity of ceramic TMOs are incompatible with the conformable, flexible form factors required for wearable nanogenerators. Dispersing TMO nanoparticles or nanofibers within flexible polymer matrices (PDMS, PVDF, PAN, PU, Ecoflex) resolves this conflict, yielding composites that combine the functional properties of the oxide with the mechanical compliance of the polymer. The design of these composites involves a complex interplay between filler loading, particle size and morphology, interfacial adhesion, and matrix crystallinity all of which must be optimized together.

For composite PENGs, PVDF is the polymer of choice because it is itself piezoelectric (β-phase $d_{33} \approx$ 20-30 pC/N) and exhibits a high dielectric constant (~12), allowing additive contributions from both the polymer and the TMO filler. $BaTiO_3$ nanoparticles (5-30 wt%) in PVDF produce composites with effective $d_{33}$ of 15-40 pC/N, depending on poling field, filler loading, and particle surface treatment [53]. For composite TENGs, PDMS is preferred because its low modulus ($E \approx$ 0.5-3 MPa) enables intimate contact with rough counter-surfaces, maximizing the real contact area; TMO fillers ($Fe_2O_3$, ZnO, $TiO_2$ at 10-20 wt%) enhance $\varepsilon_r$ without compromising flexibility [54,55]. A key challenge in composite design is particle agglomeration, which creates dielectric inhomogeneities; surface treatment with silane coupling agents or polymer brushes prior to dispersion is routinely required. [53-57]

## 3.4. Poling and Domain Engineering

For ferroelectric TMOs ($BaTiO_3$ and its composite derivatives), macroscopic piezoelectric response requires alignment of ferroelectric domains a process called poling. Random domain orientation produces a net zero macroscopic polarization and negligible piezoelectric output, even when the material has a large intrinsic $d_{33}$. Poling and domain engineering are therefore as critical as material synthesis in determining final device performance.

Conventional poling applies a DC electric field (Ep ≈ 2-5 × coercive field Ec) at elevated temperature ($T > T_{Curie}$) for 30-60 minutes, followed by cooling under field to lock in the aligned polarization state. For $BaTiO_3$ ceramics, Ec ≈ 1-3 kV/mm and $T_{Curie}$ ≈ 120 °C, so poling at 150-200 °C with 3-6 kV/mm DC fields is standard. Poled $BaTiO_3$ ceramics can achieve $d_{33}$ > 180 pC/N, approaching the bulk single-crystal value [11]. Thin film poling of $BaTiO_3$ and PVDF composites uses in-situ electric corona discharge during electrospinning or solvent evaporation, which is more scalable than contact electrode poling and achieves $d_{33}$ of 10-30 pC/N in flexible fiber composites [13]. For crystallographically textured films and oriented nanowire arrays (ZnO, AIN), the spontaneous c-axis alignment during growth provides a built-in polarization that eliminates the need for post-deposition poling a significant processing advantage. [11,13]

# 4. Titanium Oxide-Based Nanogenerators

Titanium oxides form two sub-families. Binary dioxides ($TiO_2$) are used mainly as triboelectric and dielectric materials, while perovskite titanates ($BaTiO_3$, $SrTiO_3$, $Bi_{0.5}Na_{0.5}TiO_3$ (BNT) and $CaBi_4Ti_4O_{15}$ (CBTO)) place Ti on the B-site of the $ABO_3$ structure and are ferroelectric or piezoelectric. The two are reviewed together because Ti-O bonding governs both the dielectric response of $TiO_2$ triboelectric layers and the polarisability of the perovskites. [5,8,49,58-63]

## 4.1. $TiO_2$ Nanogenerators

$TiO_2$ is widely studied in nanogenerators, mainly as a triboelectric material and as a dielectric filler in composites. Bulk anatase and rutile are centrosymmetric and so have no intrinsic piezoelectricity; their high dielectric constants, surface chemistry and chemical stability make them useful TENG materials. [8,49]

### 4.1.1. PENG and Hybrid Devices

Piezoelectric-like responses from $TiO_2$-containing structures have been obtained in two main ways: blending $TiO_2$ particles into piezoelectric PVDF to raise the composite dielectric constant, and combining $BaTiO_3$ with $TiO_2$ in core-shell structures in which $BaTiO_3$ supplies the piezoelectric response. [4,49,58]

The virus-templated $BaTiO_3$ PENG [64] uses M13 bacteriophage coat proteins to scaffold $BaTiO_3$ nanocrystal nucleation; the resulting film gives a peak Voc of ~6 V and Isc of ~300 nA under periodic bending. The multiferroic hybrid nanogenerator (MF-HG) [4] combines a piezoelectric $(1-x)BaTiO_3$-$xErFeO_3$ (BTEFO)/PDMS composite film with TENG and magnetostrictive elements. Its multi-unit device gives a maximum output of 320 V and 12 µA, compared with about 37 V for the PENG and about 110 V for the TENG alone (Figure 4C). [4,58]

### 4.1.2. TENG Devices

$TiO_2$ is mainly used as a TENG material, where its dielectric constant increases the effective capacitance of the triboelectric interface and so the charge induced in the external circuit. Three device strategies have been used: $TiO_2$ composite triboelectric layers, ALD-passivated PTFE for humidity-stable operation, and polyoxometalate (POM)-functionalised $TiO_2$ nanoarrays. [48,49,65]

The TNC-TENG uses a self-healable $TiO_2$ nanotube coating [65]; a bridge rectifier converts its AC output to DC to drive cathodic protection of carbon steel (Figure 5D). The POM-functionalised $TiO_2$ nanoarray TENG [48] uses Keplerate-type polyoxometalate films on $TiO_2$ nanoarrays; the best device gives 26.2 V, about five times the output of a device with an Ag-TNF friction layer (Figure 4A). [48,65]

ALD-$TiO_x$ passivation [49] addresses the humidity limitation of TENGs. An ALD-$TiO_x$ layer on PTFE passivates oxygen-deficient sites that would otherwise adsorb water, reducing the Voc loss rate at 99% relative humidity by about three times compared with pristine PTFE (Figure 4B). Figure 4 shows four Ti-based architectures: the POM-functionalised $TiO_2$ nanoarray TENG (A), ALD-$TiO_x$-passivated PTFE (B), the multiferroic hybrid nanogenerator (C) and the $TiO_2$ nanotube-coating TENG (D). [49]

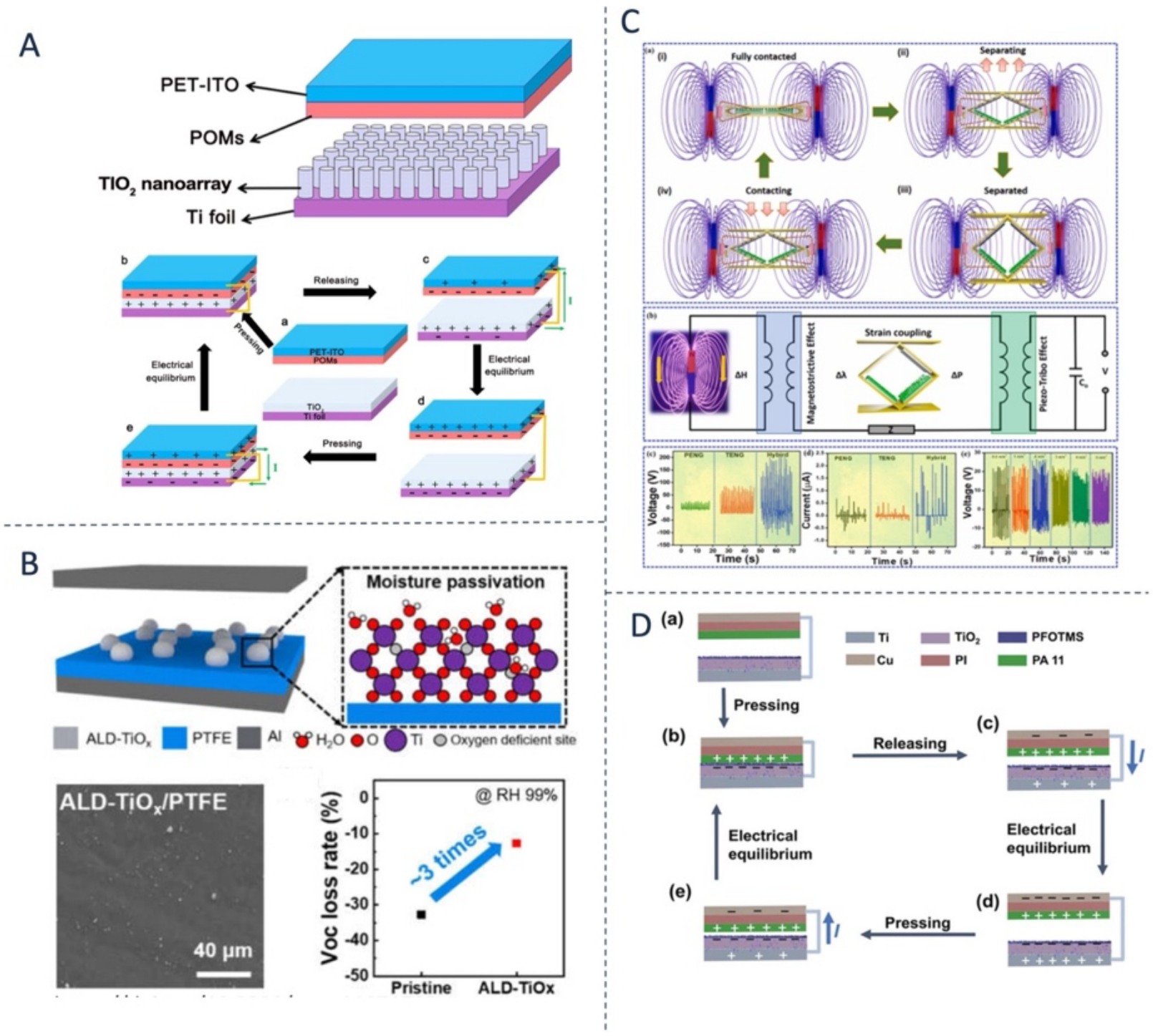

**Figure 4.** (A) Polyoxometalate (POM)-functionalized $TiO_2$ nanoarray TENG: device structure (PET-ITO/POM layer against $TiO_2$ nanoarrays on Ti foil) and (b-e) vertical contact-separation working cycle [48]. (B) Humidity passivation of PTFE by ALD-TiOx: schematic of moisture passivation at oxygen-deficient sites, SEM image of the ALD-TiOx/PTFE film, and Voc loss rate at 99% RH for pristine and ALD-TiOx-coated PTFE (~3× improvement) [49]. (C) Multiferroic hybrid nanogenerator (MF-HG): (i-iv) working mechanism in the magnetic field, mechano-magnetic and magneto-electric coupling, and voltage and current of PENG, TENG and hybrid operation [4]. (D) $TiO_2$ nanotube-coating TENG (Ti/$TiO_2$/PFOTMS against PA11/PI/Cu): contact-separation working mechanism [65]. Reproduced with permission from [4,48,49,65]. Copyright © Elsevier, 2021; American Chemical Society, 2024; Wiley-VCH, 2022; MDPI, 2021 (CC BY).

### 4.1.3. Applications

Figure 5 shows application demonstrations of Ti-based nanogenerators: self-powered magnetic-field detection with the MF-HG (A), a $BaTiO_3$-nanofiber PENG with conductive ATO paths (B), a box-type multi-unit hybrid device based on bismuth titanate-PDMS composite films (C) and cathodic protection of carbon steel with a $TiO_2$ nanotube TENG (D).

The MF-HG resolves 2-cm changes in magnet position across a 9-13 cm range [4]. The TNC-TENG provides cathodic protection of carbon steel [65]. The box-based multi-unit hybrid nanogenerator charges a 47 μF capacitor to 3.3 V in 100 s at 10 $m/s^2$ acceleration, sufficient to power a wristwatch and a scientific calculator [5]. The $BaTiO_3$/ATO nanofiber PENG delivers Voc ≈ 46 V and Isc ≈ 14.5 μA at 12 wt% ATO; the ATO conductive paths transfer the underlying charges to the surface of the composite [59]. [4,5,59,65]

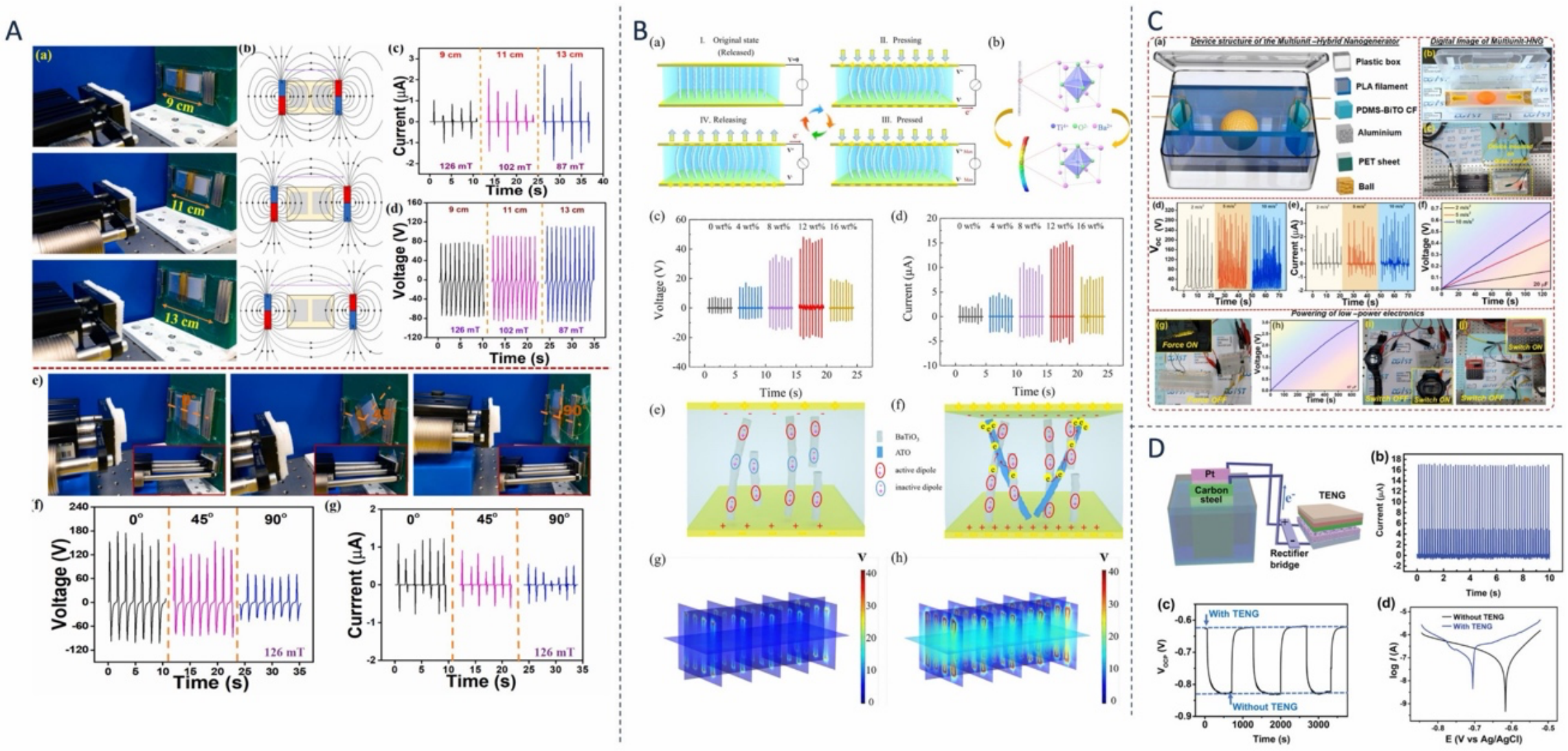

**Figure 5.** (A) Self-powered magnetic-field detection with the MF-HG: device-magnet arrangement at 9, 11 and 13 cm, field-line schematic, current and voltage at each distance, and response at 0°, 45° and 90° [4]. (B) $BaTiO_3$-nanofiber PENG with ATO conductive paths: working mechanism, Voc and Isc for different ATO contents, dipole-activation schematic, and simulated piezopotential without and with conductive paths [59]. (C) Box-type multiunit hybrid nanogenerator based on bismuth titanate-PDMS composite films: device structure and photographs, Voc and Isc at 2-10 $m/s^2$ acceleration, capacitor charging, and powering of LEDs, a wristwatch and a calculator [5]. (D) $TiO_2$ nanotube-coating TENG for cathodic protection of carbon steel: set-up, rectified current, open-circuit potential with and without the TENG, and polarization curves [65]. Reproduced with permission from [4,5,59,65]. Copyright © Elsevier, 2021; American Chemical Society, 2022; Wiley-VCH, 2022.

## 4.2. $BaTiO_3$ and Ti-Perovskite Nanogenerators

$BaTiO_3$, $SrTiO_3$, BNT, CBTO and their composites share Ti at the B-site of the $ABO_3$ perovskite structure and are reviewed here as members of the Ti-oxide family. $BaTiO_3$ is the most widely studied of these: its tetragonal phase, stable below the Curie temperature (~120 °C), has a large spontaneous polarisation arising from off-centring of $Ti^{4+}$ in the oxygen octahedron. It has been made as virus-templated nanocrystals, nanofibers and core-shell heterostructures with graphene quantum dots or $CoFe_2O_4$, so it appears in several device families in this review. [5,11,58,59,66,67]

The $BaTiO_3$/ATO nanofiber PENG [59] disperses $BaTiO_3$ nanofibers in an antimony-doped tin oxide (ATO) conductive network; the ATO conductive paths transfer charge to the surface, giving Voc ≈ 46 V and Isc ≈ 14.5 µA at 12 wt% ATO (30 kPa). The PDMS/BTO/GQD TENG [67] doped graphene quantum dots (GQD) into a PDMS/$BaTiO_3$ nanopowder composite; GQD loading was varied from 0 to 40 wt%, and 30 wt% gave the highest output (Voc ≈ 310 V, Isc ≈ 23 µA, power density ≈ 1.6 $W/m^2$). [58,59,67]

The $CoFe_2O_4$@$BaTiO_3$ core-shell TENG [66] combines triboelectric and magnetoelectric conversion in a cylindrical device: $CoFe_2O_4$ strains under an oscillating magnetic field and transfers strain to the $BaTiO_3$ shell, and a coil harvests induction in parallel with the TENG output. Among the other Ti-perovskites, the BNT-BS/NN-ST ceramic/PDMS TENG [61] gives Voc ≈ 370 V, BNT-BZT fibres [60] give ≈ 15 V, CBTO [62] gives a PENG output of ≈ 10 V, and nanopillar- and nanocone-structured $SrTiO_3$/PDMS films [63] give a TENG with Voc ≈ 130 V and Isc ≈ 1.4 µA at 9 wt% $SrTiO_3$, with a composite dielectric constant of 4.85. [60-63,66]

$BaTiO_3$ is also used in biomedical sensing and wearables. A $BaTiO_3$ nanoparticle biosensor uses piezopotential-driven current to detect biomolecular binding events without external power [68], and a flexible PENG with silver-nanowire electrodes and $BaTiO_3$ nanoparticles conforms to curved skin surfaces and powers small wearable sensors [53]. [53,68]

# 5. ZnO-Based Nanogenerators

Zinc oxide was the material in which the PENG concept was first demonstrated experimentally, in 2006 [1], and it remains one of the most studied TMOs for both piezoelectric and triboelectric energy harvesting. Its hexagonal wurtzite structure (space group $P6_3mc$) is piezoelectric along the c-axis, and solution growth routes give good control over nanostructure and surface chemistry. [1,44,69]

## 5.1. PENG Devices

Wang and Song [1] demonstrated the first ZnO PENG using vertically aligned ZnO nanowire arrays deflected by a conductive AFM tip. Later devices have raised the output through nanostructure control or by integrating ZnO into flexible polymer films. In the ZnO/PAN nanofabric PENG [70], ZnO nanorods grown on electrospun PAN nanofibers increase the pressure sensitivity and vibrational energy-harvesting ability compared with pristine PAN. [1,17,18,69-71]

The PVDF-ZnO NW/nylon-ZnO NW TENG [44] uses two electrospun membranes with ZnO nanowires aligned along the fibre axis as its triboelectric layers, which promotes the β-phase of PVDF and the $\delta'$-phase of nylon. Its peak output is 330 V, 10 µA and 150 nC under 100 N at 3.2 Hz, and its maximum power density is about 3.0 $W/m^2$ at 10-20 MΩ. The ZAZ (ZnO/Ag/ZnO) PENG [72] uses ZnO films on Al foil joined with Ag paste and gives a peak-to-peak voltage of 2.5 V (Figure 6C). [44,69,72]

## 5.2. TENG Devices

ZnO TENGs exploit the tunable ZnO surface to optimise triboelectric charge density against different counter-materials. The ZnO@MOP core-shell nanospheres [51] coat piezoelectric ZnO nanorod aggregates with a triboelectric microporous organic polymer (MOP). Compared with ZnO or MOP alone, the resulting piezo-triboelectric generators give peak-to-peak voltages up to 534 V, a maximum power density of 1.19 $mW\ cm^{-2}$ and durability over 30,000 cycles (Figure 6B). [44,51]

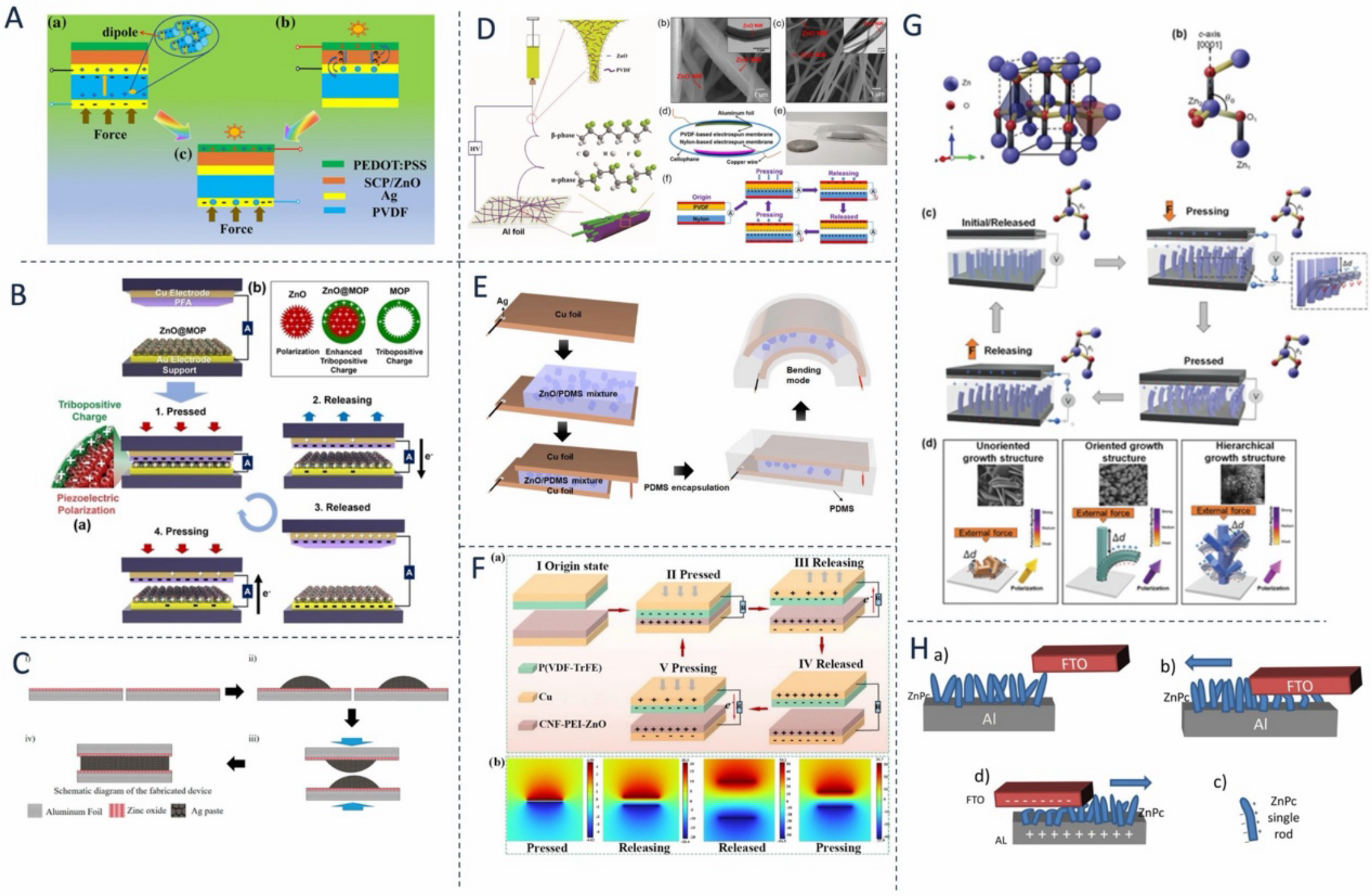

**Figure 6.** (A) Photovoltaic-assisted piezoelectric hybrid unit nanogenerator (PEDOT:PSS/SCP-ZnO/Ag/PVDF): working mechanism under force, light, and both together [73]. (B) ZnO@microporous organic polymer (ZnO@MOP) piezo-triboelectric nanogenerator: device and four-step working cycle, and charge generation in ZnO, ZnO@MOP and MOP [51]. (C) Fabrication of the Al-foil sandwich-type ZnO/Ag/ZnO (ZAZ) PENG [72]. (D) Electrospun PVDF-ZnO NW and nylon-ZnO NW membranes: preparation, SEM images, device structure and TENG working mechanism [44]. (E) Fabrication of a flexible PENG with ZnO nanostructures encapsulated in PDMS [69]. (F) P(VDF-TrFE) against CNF-PEI-ZnO TENG: working mechanism and simulated potential distribution [74]. (G) Wurtzite ZnO structure and working mechanism of a hybrid piezo/triboelectric nanogenerator with unoriented, oriented and hierarchical ZnO growth structures [75]. (H) Zinc phthalocyanine (ZnPc) nanorod PENG operated by rubbing an FTO electrode [76]. Reproduced

with permission from [44,51,69,72-76]. Copyright © American Chemical Society, 2024; Springer Nature, 2020; Wiley-VCH, 2022; AIP Publishing, 2020 (CC BY); Elsevier, 2020, 2021.

The PVDF-ZnO NW/nylon-ZnO NW TENG [44] places ZnO nanostructures on both friction surfaces. The bilayer separates charge generation (ZnO nanostructures) from mechanical support (PVDF, nylon) and current collection (aluminium electrodes). Its short-circuit current stayed stable after about 40 minutes of continuous operation at 3.2 Hz; no cycle-count stability test is reported, but the result is relevant for wearable use. Figure 6 gathers the working principles of representative ZnO-based devices: a photovoltaic-assisted piezoelectric hybrid unit (A), the ZnO@MOP piezo-triboelectric generator (B), the ZAZ sandwich PENG (C), the PVDF/nylon-ZnO NW TENG (D), a ZnO/PDMS PENG (E), a cellulose-aerogel TENG with CNF-PEI-ZnO (F), hybrid generators with different ZnO growth structures (G) and, for comparison, a zinc phthalocyanine nanorod PENG (H). [44,51]

## 5.3. Applications

ZnO nanogenerators have been used in a range of self-powered systems. A ZnO NW PENG [71] serves as a self-powered wireless sensor. Triboelectric voltage has been used to polarize a ZnO/Ag UV sensor and tune its Schottky barrier, increasing its UV sensitivity [77], and an early nanogenerator-driven system transmitted sensor data wirelessly without external power [78]. The ZnO/PAN nanofabric [70] serves as a wearable power source and a pressure sensor, demonstrated in a self-heating insole for human activity monitoring and personal thermal management (Figure 7A). The PVDF-ZnO NW/nylon-ZnO NW TENG [44] directly lights more than 100 LEDs and charges a 10 µF capacitor to 1 V in about 60 s (Figure 7B). Carbon-coated ZnO nanoparticles embedded in electrospun PVDF nanofibers boost both piezoelectric and triboelectric response for wearable sensors [79]. Figure 7 collects these demonstrations. [44,51,70,71,77-80]

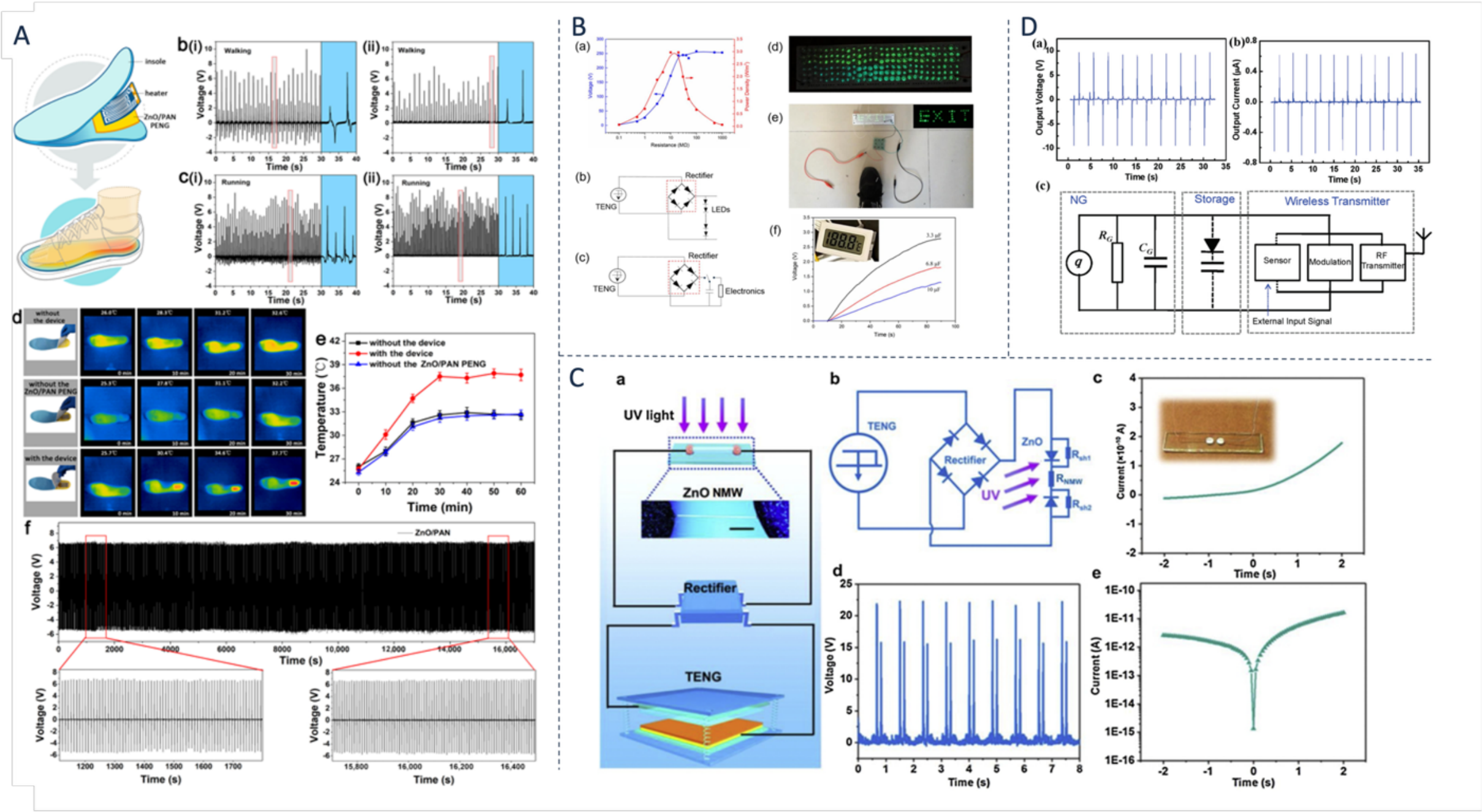

**Figure 7.** (A) ZnO/PAN nanofabric PENG in a self-heating insole: device schematic, output during walking and running, infrared images and surface temperature, and long-term cycling [70]. (B) PVDF-ZnO NW/nylon-ZnO NW TENG: output versus load resistance, rectifier circuits, LED array and “EXIT” sign lit by foot tapping, and capacitor charging [44]. (C) Triboelectric-polarization-enhanced ZnO UV sensor: set-up with TENG and rectifier, circuit, current-voltage characteristics and TENG output voltage [77]. (D) Self-powered system with wireless data transmission: output voltage and current of the nanogenerator and circuit of the generator-storage-transmitter system [78]. Reproduced with permission from [44,70,77,78]. Copyright © American Chemical Society, 2011, 2020; Elsevier, 2020.

# 6. Iron Oxide-Based Nanogenerators

Iron oxides hematite ($α-Fe_2O_3$), maghemite ($γ-Fe_2O_3$) and magnetite ($Fe_3O_4$) bring a distinctive combination of properties to nanogenerators: high surface area, chemical stability, facile synthesis by hydrothermal or co-precipitation routes, and, for the ferrimagnetic $\gamma$-$Fe_2O_3$ and $Fe_3O_4$, a magnetic response that lets devices be driven or tuned by an external magnet. None of these oxides is piezoelectric in bulk, so they are used either as fillers that modify the surface charge and dielectric constant of triboelectric layers or as additives that promote the piezoelectric β-phase of PVDF. [54,55,81,82]

## 6.1. Working Mechanisms

Iron oxide nanogenerators therefore operate in two ways. In TENGs, iron oxide nanoparticles are dispersed in, or coated on, a triboelectric polymer such as PDMS or PVDF, and the device follows the usual contact-separation cycle of contact electrification and electrostatic induction. In PENGs, $Fe_2O_3$ nanoparticles are added to electrospun PVDF, where they raise the fraction of the piezoelectric β-phase. Because maghemite is ferrimagnetic, a $\gamma$-$Fe_2O_3$/PVDF TENG can also be driven without contact by a moving magnet, a magneto-triboelectric mode not available to non-magnetic oxides. [54,82,83]

Figure 8 collects representative device structures. Fe/Co metal-organic framework (MOF)-PVDF composite nanofibers paired with nylon-6,6 nanofibers form a fully fibrous, flexible TENG (panel A) [55]. Iron nanoparticle/carbon nanotube composites coated on eggshell membranes serve as flexible electrodes in a TENG with 3D-printed PLA and Ecoflex contact layers (panel B) [81], and a PVDF/PET dielectric-dielectric TENG (panel C) illustrates the underlying contact-separation operation [84]. In the contact-separation TENG of panel D, an iron oxide/polyaniline (IOP) composite is either mixed into or wiped onto PDMS; the magnetic flux density of the IOP samples (432-513 G) varies with the iron precursor ratio [54]. Electrospinning PVDF with $Fe_2O_3$ nanoparticles (panel E) raises the PENG output from 0.93 V for undoped β-PVDF to 1.39 V at 0.4 wt% $Fe_2O_3$ [82].

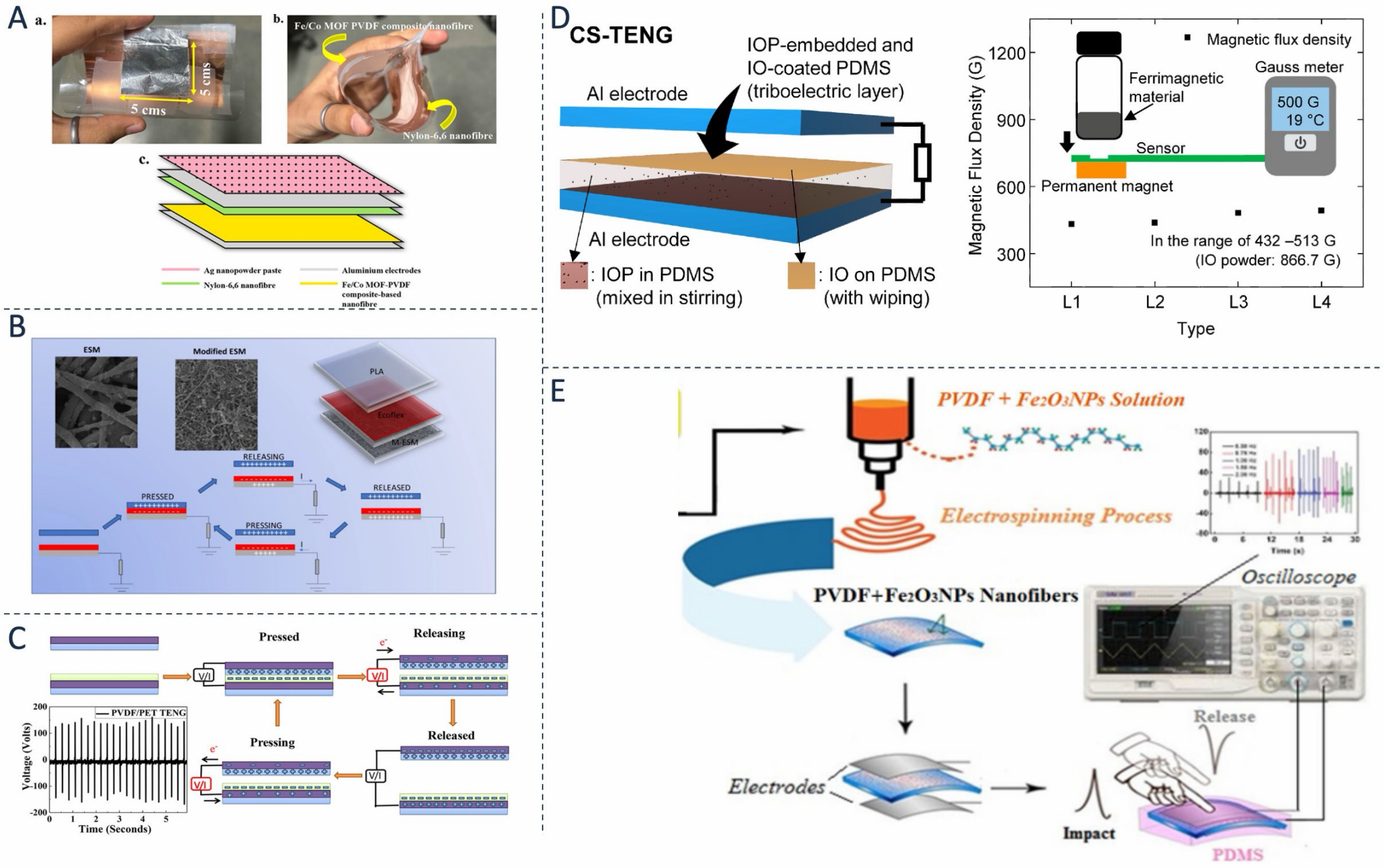

**Figure 8.** (A) Fe/Co metal-organic framework (MOF)-PVDF composite nanofiber TENG: photographs of the device and the Fe/Co MOF-PVDF and nylon-6,6 nanofiber layers, and layer structure [55]. (B) TENG with eggshell-membrane (ESM) electrodes modified with iron nanoparticle/carbon nanotube composites, against 3D-printed PLA and Ecoflex layers: SEM images of pristine and modified ESM, device assembly and working mechanism [81]. (C) Hybrid PVDF/PET dielectric-dielectric TENG: contact-separation working cycle and voltage output [84]. (D) Iron oxide/polyaniline (IOP) composite CS-TENG: device schematic and magnetic flux density of the IOP samples [54]. (E) Electrospun PVDF/$Fe_2O_3$-nanoparticle nanogenerator: fabrication and impact-driven output measurement [82]. Reproduced with permission from [54,55,81,82,84]. Copyright © American Chemical Society, 2025; MDPI, 2024 (CC BY); Springer Nature, 2020, 2024 (CC BY); Universiti Malaysia Perlis, 2026.

## 6.2. Applications

The magnetic and electrochemical versatility of iron oxides extends nanogenerator applications beyond conventional energy harvesting. The demonstrations in Figure 9 range from wearable patches and security sensors to self-powered protective equipment, integrated energy storage and drug delivery.

The IOP composite CS-TENG reaches its highest output (~90 V) at an optimized IOP loading of 0.5 wt% and has been developed as a self-powered intrusion-detection sensor (panel B) [54]. The Fe/Co MOF-PVDF nanofiber TENG is integrated into a face mask as a self-powered sterilizing device (panel D) [55]. Processed human hair as the tribopositive layer and $\alpha$-$Fe_2O_3$ nanoparticles in PDMS as the tribonegative layer turn hair waste into a wearable power source (panel C) [85]. Maghemite ($\gamma$-$Fe_2O_3$)/PVDF nanocomposite films give a transparent, flexible TENG that, at 15 wt% $\gamma$-$Fe_2O_3$, lights 108 blue LEDs and charges capacitors faster than pure PVDF (panel G) [83]. Electrodes of iron nanoparticle/carbon nanotube composites with polypyrrole serve both as TENG layers and as supercapacitor electrodes: the TENG output is stable over 6,000 cycles and charges 1-10 μF capacitors and a CNT-Fe/PPy supercapacitor through a bridge rectifier (panel F) [81]. For comparison, Figure 9 also includes an iron-free, autonomously adhesive and transparent polyionic triboelectric patch that illustrates the skin-mounted format these devices target (panel A) [86], and an implantable magnet TENG (MTENG) that reaches ~70 V after implantation and controls drug release from doxorubicin-loaded red blood cells (panel E) [87].

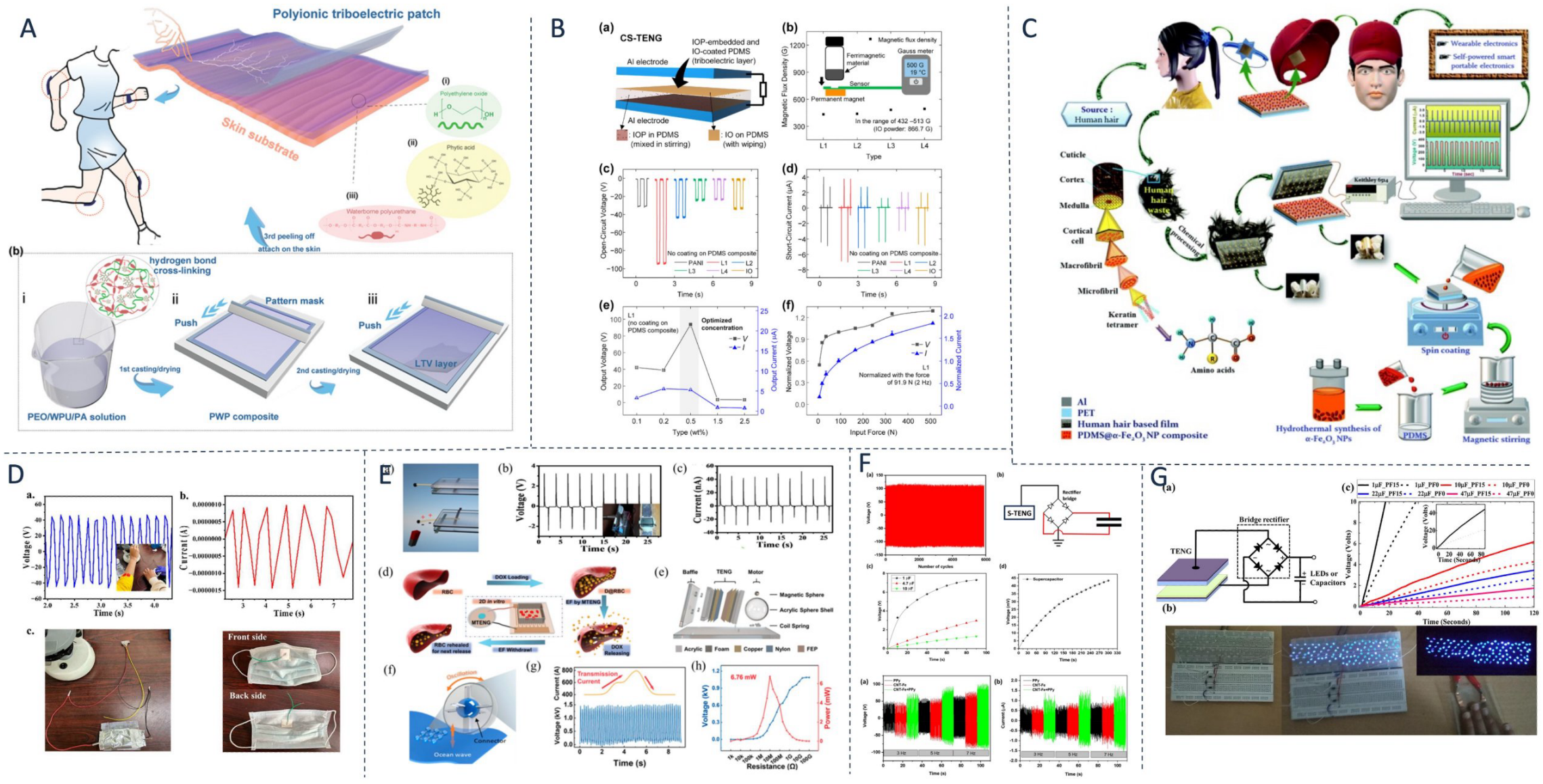

**Figure 9.** (A) Solid-state polyionic triboelectric patch: wearable use and preparation of the PEO/WPU/phytic acid composite [86]. (B) Iron oxide/polyaniline CS-TENG: device, magnetic flux density, Voc and Isc for different compositions, and force dependence [54]. (C) Human-hair and $\alpha$-$Fe_2O_3$/PDMS TENG: from hair-waste processing and $\alpha$-$Fe_2O_3$ nanoparticle synthesis to wearable self-powered electronics [85]. (D) Fe/Co MOF-PVDF nanofiber TENG in a self-powered sterilizing face mask: voltage, current, mask integration and antibacterial test [55]. (E) Magnetically driven nanogenerators, including the implantable magnet TENG (MTENG) that controls doxorubicin release from red blood cells [87]. (F) CNT-Fe/PPy TENG: cycling stability, rectifier circuit, capacitor and supercapacitor charging, and output at 3-7 Hz [81]. (G) Maghemite ($\gamma$-$Fe_2O_3$)/PVDF TENG: rectifier circuit, capacitor charging and 108 blue LEDs [83]. Reproduced with permission from [54,55,81,83,85-87]. Copyright © Wiley-VCH, 2019, 2021; MDPI, 2024 (CC BY); Royal Society of Chemistry, 2021 (CC BY-NC); American Chemical Society, 2019, 2025; Springer Nature, 2024 (CC BY).

# 7. Other Transition Metal Oxide Nanogenerators

Beyond the Ti-oxide family (Section 4), ZnO (Section 5), and iron oxides (Section 6), a growing cohort of transition metal oxides is attracting nanogenerator attention. This section surveys manganese oxide, tin oxide, vanadium oxide, tungsten oxide, and cobalt ferrite composites each bringing functional properties that complement or extend the established TMO systems. Working mechanisms and application demonstrations are presented together for each material group.

## 7.1. Manganese Oxide, Tin Oxide, Vanadium Oxide, and Tungsten Oxide

While $BaTiO_3$ and the classical piezoelectric TMOs have dominated the nanogenerator literature, a growing cohort of less-explored transition metal oxides is beginning to attract serious attention. Manganese dioxide, tin oxide, vanadium oxides, and tungsten trioxide each bring distinct functional attributes pseudocapacitive charge storage, high dielectric constant, intrinsic photoluminescence, and electrochromic activity, respectively that enable nanogenerator architectures with capabilities beyond simple energy conversion.

$\beta$-$MnO_2$ (rutile structure) is used as a TENG triboelectric layer owing to its high surface area and intermediate triboelectric position. $MnO_2$ nanowires coated with sub-10 nm conjugated microporous polymer shells become strongly tribopositive, reaching outputs of up to 576 V and a peak power density of 1.31 mW/$cm^2$ [88]. SnOx nanoparticles combined with onion-tunic and other waste biomaterials give green TENGs that power a digital wristwatch and LED arrays [89,90]. The phosphor zinc vanadate ($Zn_3V_2O_8$, ZVO) was introduced into a TENG for the first time by Rakshita et al.; the device delivers 515 V, 178 μA and 6.9 W/$m^2$ while emitting visible photoluminescence that is unchanged after 4,000 contact cycles [91]. $WO_3$ is used in a gel-$WO_3$ supercapacitor that stores the rectified TENG output, forming an integrated self-charging power unit [88-92].

Ternary transition metal oxides offer additional compositional flexibility beyond the binary oxides above. Zinc stannate ($ZnSnO_3$) adopts a non-centrosymmetric perovskite structure; $ZnSnO_3$ nanocubes combined with multiwall carbon nanotubes in PDMS form a self-poled flexible PENG giving ~40 V and ~0.4 μA under finger impact without electrical poling [93], demonstrating that the TMO design space extends well beyond the binary oxides that have dominated the literature to date. [93]

## 7.2. Working Mechanisms

The structural and functional diversity of the TMO family described above is matched by a correspondingly broad range of device operating principles. Figure 10 assembles six representative device illustrations a triboelectric-electromagnetic hybrid based on $CoFe_2O_4@BaTiO_3$ nanoparticles, a NiO-CuO/PVDF nanofiber TENG, an all-inorganic $Mo_6S_3I_6$/ITO TENG, a flexible latex/PTFE TENG, the virus-templated $BaTiO_3$ PENG and, from the tribology literature, nanosheet/nanorod tribofilm formation to convey the breadth of engineering approaches beyond the ZnO and $TiO_2$ systems discussed above.

Panel a shows the $CoFe_2O_4@BaTiO_3$ core-shell nanoparticle nanogenerator, which couples triboelectric and electromagnetic harvesting in one device; electrostatic charge-potential measurements identify the $CoFe_2O_4@BaTiO_3$/PVA layer as electropositive and PTFE as electronegative [66]. In panel b, NiO-CuO nanoparticles loaded into electrospun PVDF nanofibers (PNC) raise the charge-holding capacity of the tribonegative layer; against a nitrile-glove counter layer the transferred charge peaks at ~147 nC for the 6PNC55 composition [94]. Panel c illustrates an all-inorganic TENG in which $Mo_6S_3I_6$ contacts ITO or PTFE, with energy-band diagrams rationalizing the direction of charge transfer at each interface [95]. The latex/PTFE flexible TENG in panel d charges capacitors, lights an LED array and responds to bending angle (30°, 45°, 60°), walking, running and joint motion [96]. Panel e shows the virus-templated $BaTiO_3$ flexible PENG, in which M13-phage-directed $BaTiO_3$ nanostructures embedded in PDMS generate ~6 V and ~300 nA under bending [64]. Panel f, from a tribology study, depicts tribofilm formation by nanosheet and nanorod additives in paraffin oil under four-ball loading [97].

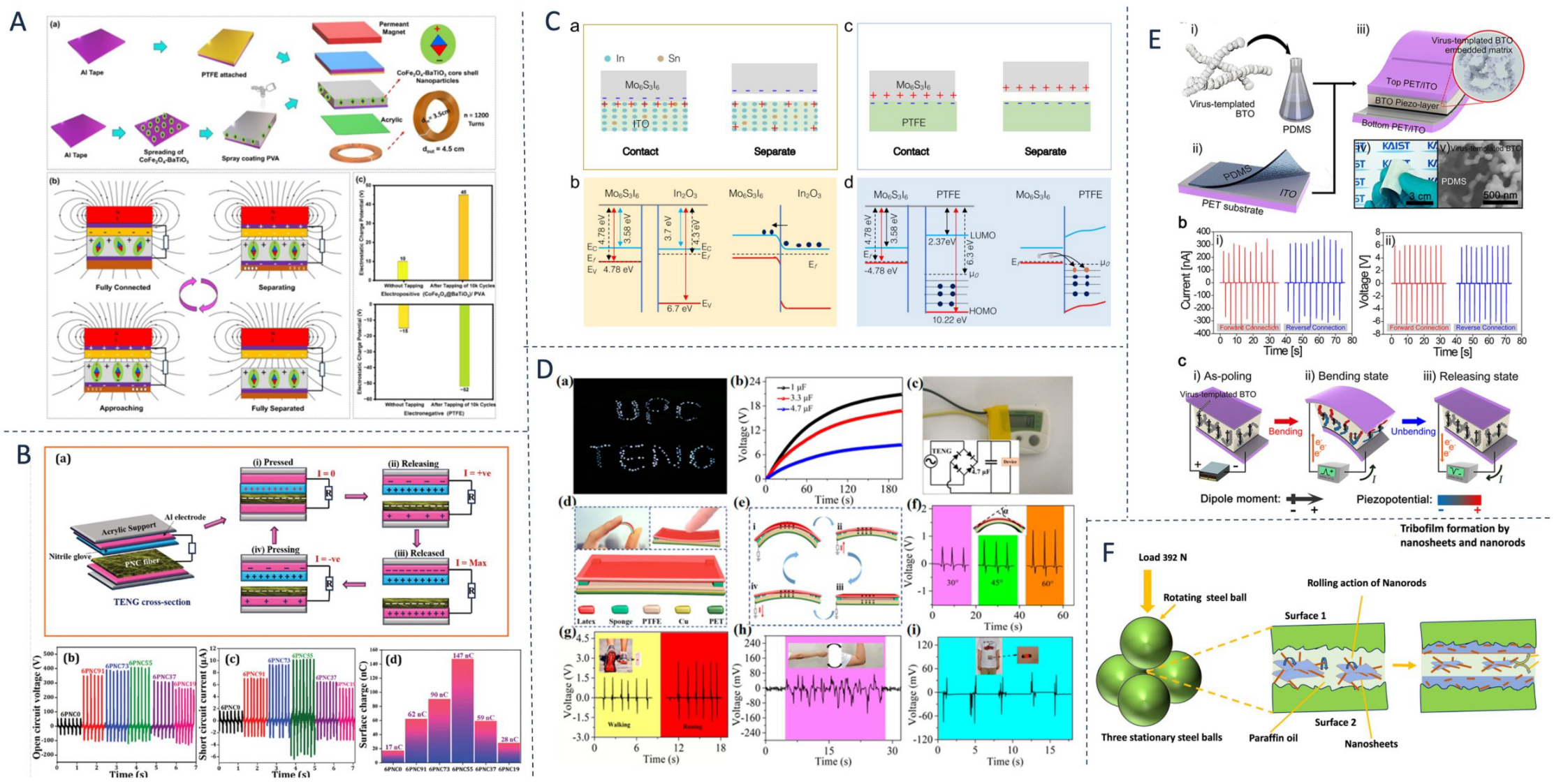

**Figure 10.** (A) $CoFe_2O_4$@$BaTiO_3$ core-shell nanoparticle triboelectric-electromagnetic nanogenerator: fabrication flow, operating cycle, and electrostatic charge potential of the electropositive ($CoFe_2O_4$@$BaTiO_3$/PVA) and electronegative (PTFE) layers [66]. (B) PVDF/NiO-CuO (PNC) nanofiber TENG with a nitrile-glove counter layer: device cross-section, four-step contact-separation cycle, and Voc, Isc and transferred charge for different PNC compositions [94]. (C) $Mo_6S_3I_6$-based all-inorganic TENG: charge distribution on contact and separation against ITO and PTFE, with the corresponding energy-band diagrams [95]. (D) Latex/PTFE flexible TENG: LED array, capacitor charging, device structure (latex/sponge/PTFE/Cu/PET), working cycle, bending-angle response (30°, 45°, 60°), and outputs during walking, running, elbow bending and chest motion [96]. (E) Virus-templated $BaTiO_3$ flexible PENG: fabrication, Isc and Voc under forward and reverse connection, and bending-releasing mechanism [64]. (F) Tribofilm formation by nanosheet and nanorod additives in paraffin oil during four-ball testing (392 N load) [97]. Reproduced with permission from [64,66,94-97]. Copyright © Elsevier, 2021, 2024; Wiley-VCH, 2025; American Chemical Society, 2013, 2021, 2024.

## 7.3. Applications

Figure 11 collects application demonstrations for $SnO_2$, ZVO, and $WO_3$-based nanogenerators. These examples illustrate how the unique functional properties of each material dielectric enhancement, photoluminescence, and electrochromic supercapacitance translate into novel self-powered system architectures that extend the application landscape of TMO-based energy harvesting well beyond simple mechanical power generation.

The $SnO_2$/organic TENG wristwatch system (Figure 11B) demonstrates direct self-powered timekeeping: the TENG charges a capacitor via bridge rectifier, powering a commercial digital wristwatch through periodic manual contact-separation on the hand surface [89,90]. The ZVO luminescent TENG (Figure 11A) confirms that both triboelectric electrical output and photoluminescence (peak ~560 nm) are stable over 4,000 cycles, with PL spectra before and after cycling overlapping precisely validating long-term structural integrity of the ZVO film under repeated mechanical loading [91]. The $WO_3$-integrated TENG-supercapacitor system (Figure 11C) represents the most sophisticated integration in this review: the AC TENG output (peaks of ~200 V at 5 Hz) is rectified and stored in a gel-$WO_3$ supercapacitor whose capacitance exceeds that of the plain gel capacitor, forming a compact hand-worn power unit [89-92].

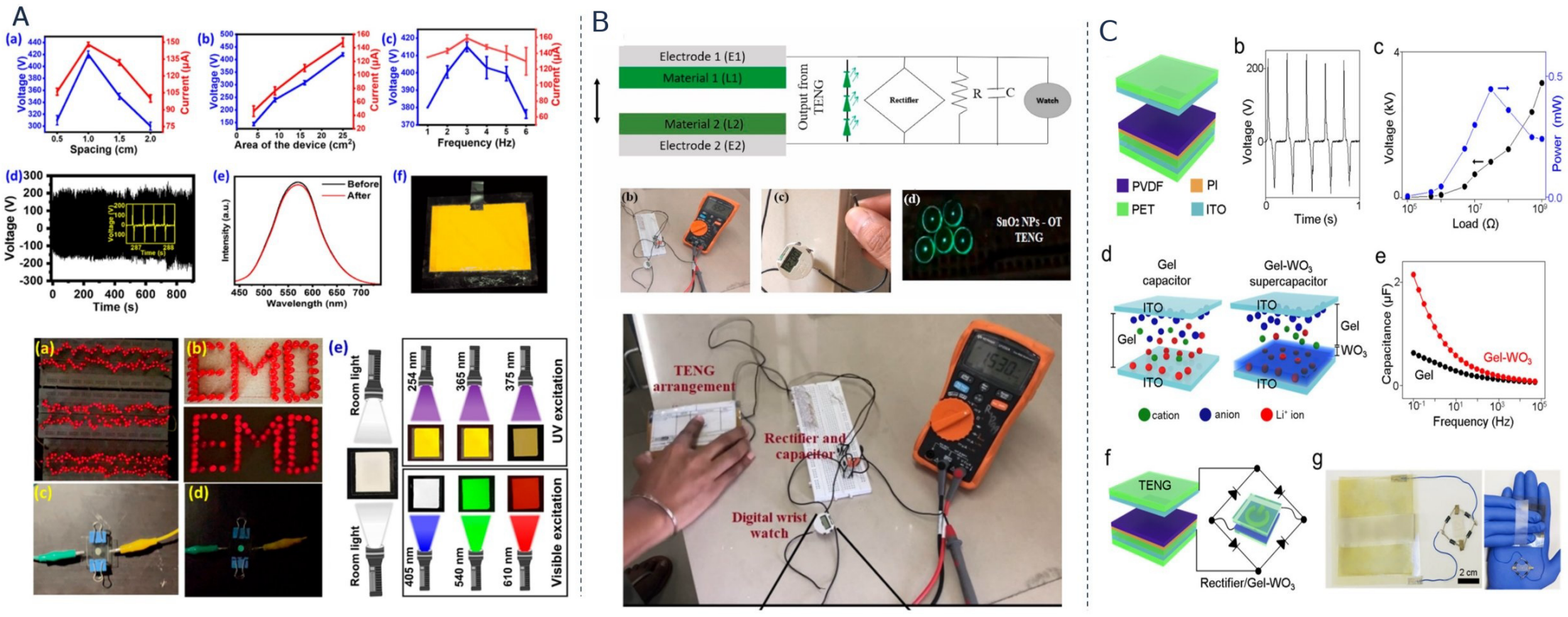

**Figure 11.** (A) $Zn_3V_2O_8$ (ZVO) phosphor-based TENG: effect of layer spacing, device area and frequency on output, 4,000-cycle stability, photoluminescence before and after cycling, and LED and electroluminescent-device demonstrations [91]. (B) SnOx-based green TENGs: rectifier circuit and powering of a digital wristwatch and LEDs [89,90]. (C) TENG integrated with an ion-gel/$WO_3$ supercapacitor: device structure, output, capacitance of gel and gel-$WO_3$, and the integrated wearable power unit [92]. Reproduced with permission from [89-92]. Copyright © Elsevier, 2022; American Chemical Society, 2020, 2022, 2024.

## 8. Comparative Overview of TMO Nanogenerators

Having surveyed each TMO system in detail, it is instructive to consolidate the key materials parameters and device performance metrics side by side. Such a comparison serves two purposes: it allows direct performance benchmarking across materials and device modes, and it reveals structure-property trends that can guide the selection of a TMO for a new application. Tables 1-5 present a comprehensive multi-dimensional comparison of all TMO systems discussed in this review: Table 1 covers fundamental materials parameters and peak performance; Table 2 benchmarks specific applications; Table 3 catalogues synthesis routes and morphology control; Table 4 compares durability and cycling stability; and Table 5 summarises key figures of merit including power density and cost. Table 1 presents verified materials data. Piezoelectric coefficients are bulk values from standard references [11]; crystal structures are confirmed by space group symmetry. Open-circuit voltages are the best-reported values from the specific references cited in this article. Materials marked " " for $d_{33}$ are centrosymmetric in the bulk and are used exclusively or predominantly as TENG materials. [11]

Figure 12 compares output voltages reported for representative devices across the TMO families reviewed here, using values stated in the cited papers. The highest reported outputs are the P2VP@$BaTiO_3$ double-layer TENG (821 V) [98], the F-$TiO_2$/PMMA TENG (1200 V) [99] and the MXene/CuO TENG (810 V) [96], followed by the ZnO@MOP piezo-triboelectric generator (534 V peak-to-peak) [51]. Among Ti-based oxides and titanates, the $TiO_2$ nanotube-coating TENG (220 V) [65], the BNT-BS TENG (370 V) [61] and the $BaTiO_3$-GQD/PDMS TENG (310 V) [67] lead the set. Zn-based devices range from the ZnO/Nylon-11 generator (330 V) [44] and the 30 nm ZnO/PDMS TENG (210 V) [100] down to the Li-doped ZnO/MXene PENG (10 V) [101]. Iron-oxide devices span 1.39 V for an $Fe_2O_3$/PVDF PENG [82] to 93.86 V for the $Fe_3O_4$/PANI intrusion-detection TENG [54]. Because test conditions (force, frequency, device area and load) differ between studies, these values indicate trends rather than a strict ranking, and peak output reflects surface and interface engineering as much as intrinsic oxide properties.

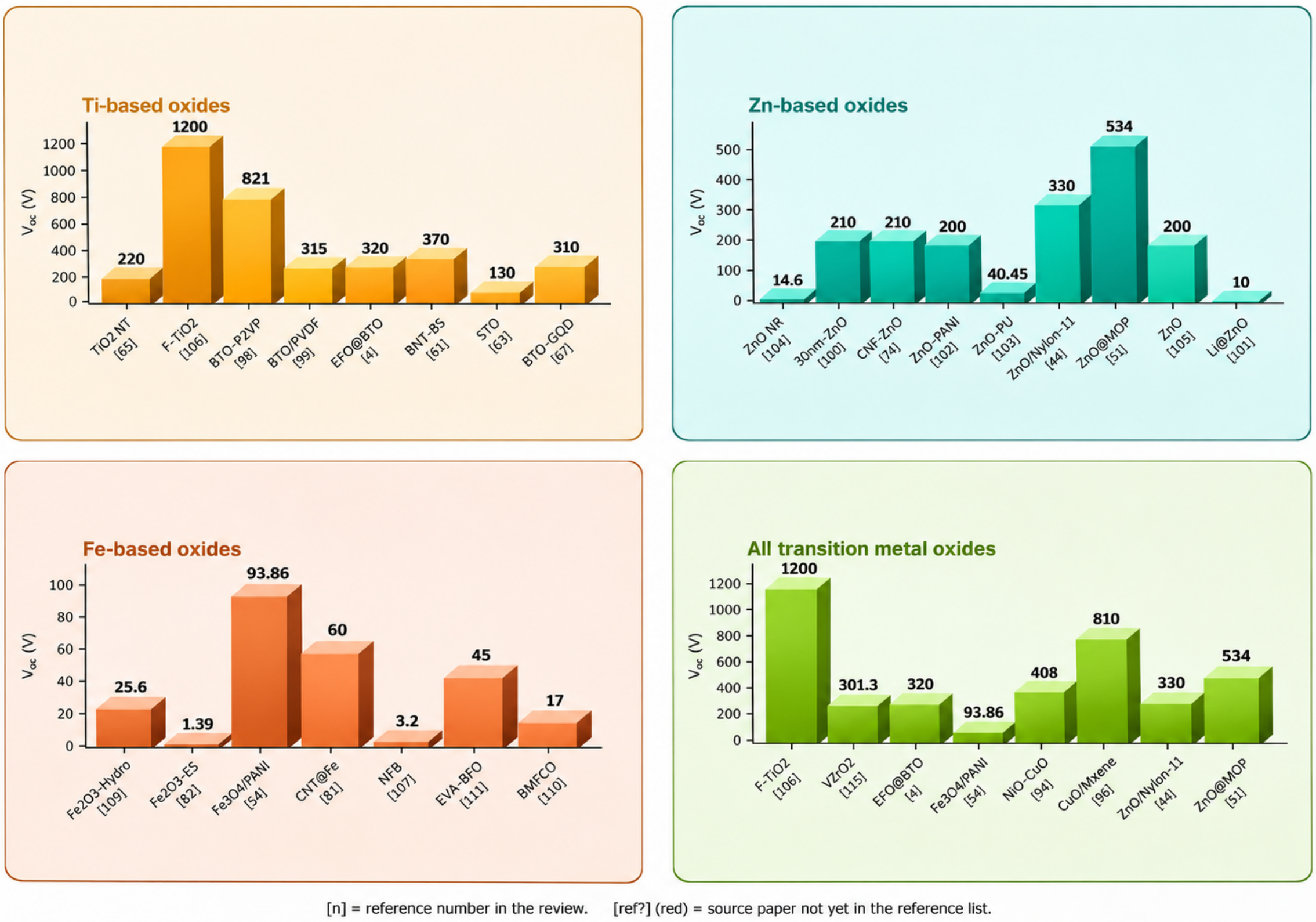

**Figure 12.** Output voltages (Voc) reported for representative TMO nanogenerators, grouped as Ti-based oxides and titanates (top left), Zn-based oxides (top right), Fe-based oxides (bottom left) and all transition metal oxides (bottom right).

Figure 13 provides a comparative energy band diagram for the principal TMO systems reviewed, aligning their conduction band minima (CBM) and valence band maxima (VBM) on the vacuum scale. This diagram encodes three categories of information simultaneously: (i) band gap (CBM − VBM), which governs light absorption and photocatalytic activity in bifunctional devices; (ii) CBM position relative to the vacuum level, which determines electron affinity and surface charge sign in triboelectric contact; and (iii) band alignment between pairs of TMOs, which controls charge transfer at hetero-interfaces in composite and core-shell devices. Band-edge energies are taken from the calculated values compiled by Xu and Schoonen [102].

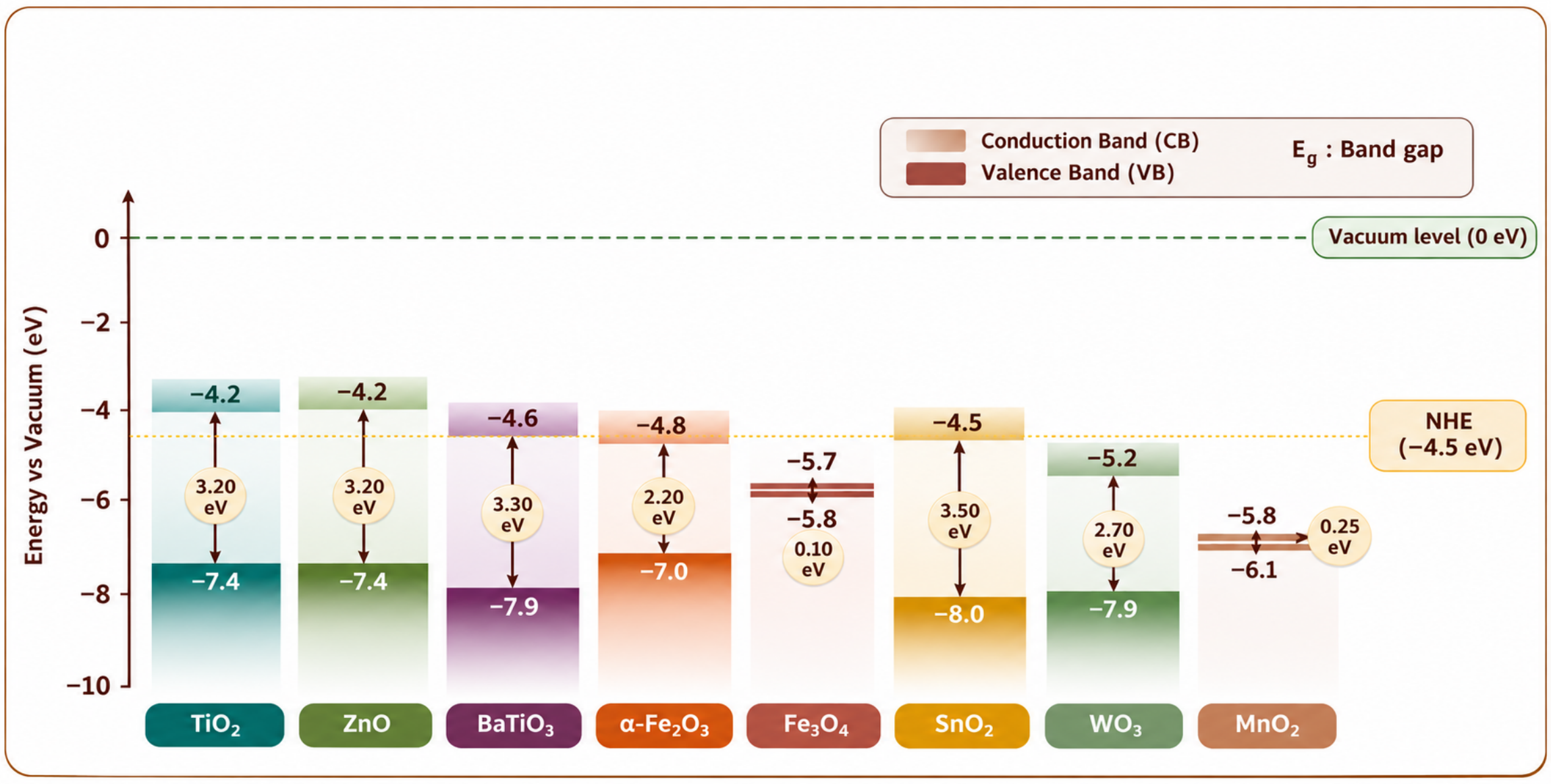

**Figure 13.** Comparative energy band diagram for the TMO nanogenerator materials reviewed, referenced to the vacuum level (0 eV, dashed line). Each bar spans the valence band maximum (VBM, lower edge) to the conduction band minimum (CBM, upper edge), and the band gap (Eg) is shown between them. Conduction band edges are the calculated values of Xu and Schoonen [102]

**Table 1. Comparative materials parameters and device performance metrics for TMO-based nanogenerators.**

| Material | Crystal System | $d_{33}$ (pC/N) | $\varepsilon_r$ (bulk) | Device Mode | Peak Voc (V) | Key Application | Ref(s) |
| --- | --- | --- | --- | --- | --- | --- | --- |
| $TiO_2$ | Tetragonal (anatase $I4_1/amd$; rutile $P4_2/mnm$) | † | 48 (anatase) | TENG | ~220 | Corrosion protection; humidity-stable TENG | [48,49,65] |
| ZnO | Hexagonal wurtzite ($P6_3mc$) | 12.4 (bulk); 20-40 (NW) | 8.5 | PENG + TENG | ~330 (TENG); ~80 (PENG) | Wireless sensor; smart insole | [44,70,71] |
| $BaTiO_3$ | Tetragonal perovskite (P4mm, T < 120 °C) | ~190 (ceramic) | ~300 (RT) | PENG | ~46 | High-output PENG; implantable biomedical | [5,58,59] |
| Iron oxide ($\alpha$-$Fe_2O_3/Fe_3O_4$) | Trigonal corundum ($R\bar{3}c$) / cubic inverse spinel | | 12-25 | TENG | ~94 | Intrusion-detection sensor; wearable | [54,55] |
| $Fe_3O_4$ | Cubic inverse spinel ($Fd\bar{3}m$) | | ~80 | TENG | ~60 | TENG-supercapacitor electrodes; wearable | [81] |
| $MnO_2$ | Tetragonal ($\beta$-$MnO_2$, $P4_2/mnm$) | | High (pseudocap.) | TENG | ~576 | Tribopositive nanowire layer ($MnO_2$@CMP) | [88] |
| $SnO_2$ | Tetragonal rutile ($P4_2/mnm$) | | 13.5 | TENG | ~19 | Self-powered wristwatch; LED array | [89] |
| $Zn_3V_2O_8$ (ZVO) | Orthovanadate phosphor | | ~20 | TENG | ~515 | Luminescent TENG; dual energy-optical output | [91] |
| $WO_3$ | Monoclinic ($P2_1/n$, RT) | | ~300 | TENG + SC | N/R | Integrated TENG-supercapacitor wearable system | [92] |
| $CoFe_2O_4$@$BaTiO_3$ | Spinel core @ perovskite shell | ~80 (composite) | ~500 (composite) | TENG + ME | **~250** | Magnetoelectric energy harvesting; AC magnetic sensing | [66] |
| $SrTiO_3$ | Cubic perovskite ($Pm\bar{3}m$) | ~5 | ~300 (RT) | TENG | ~130 | Flexible wearable TENG patch; anti-static coating | [63] |
| $Bi_{0.5}Na_{0.5}TiO_3$ (BNT) | Rhombohedral perovskite (R3c) | ~73 (ceramic) | ~900 (RT) | TENG | ~370 | High-V lead-free TENG; wearable electronics | [61] |
| $CaBi_4Ti_4O_{15}$ (CBTO) | Layered Aurivillius perovskite | ~45 (ceramic) | ~250 | PENG | ~23 | Lead-free high-temperature piezo tile; wearable PENG | [62] |
| $BaTiO_3$-GQD | Tetragonal perovskite + graphene QD | ~190 + QD enhancement | ~300 | TENG | ~310 | High-output carbon-enhanced TENG; transparent films | [67] |
| $\alpha$-$Fe_2O_3$/PVDF (PENG) | Trigonal corundum ($R\bar{3}c$) + $\beta$-PVDF | - | 12-25 | PENG | 1.39 | Flexible piezo patch; structural health monitoring | [82,103] |
| $BiFeO_3$ | Rhombohedral perovskite (R3c) | ~60 (ceramic) | ~50 | TENG | ~45 | Lead-free multiferroic TENG; flexible wearable | [104,105] |
| $CoFe_2O_4$/PVDF | Cubic spinel in $\beta$-PVDF matrix | ~80 (composite) | ~200 | PENG | ~9.5 | Magnetostrictive PENG film; self-powered sensor | [106] |
| $V_2O_5$ | Orthorhombic layered (Pmmn) | - | ~10 | TENG | ~280 | Sliding TENG; high-humidity self-powered sensor | [107] |
| NiO / NiO-CuO | Cubic ($Fm\bar{3}m$) / cubic binary oxide | - | ~12 | TENG | ~408 | High-output binary-oxide PVDF TENG; wearable patch | [94,108] |
| $La_2CuMnO_6$ | Double perovskite (P21/n) | - | ~250 | PENG | ~20 | Double-perovskite ferroelectric PENG; health monitoring | [109] |

**†** $TiO_2$ anatase ($I4_1/amd$) and rutile ($P4_2/mnm$) are centrosymmetric; nano-scale piezo-like response arises from flexoelectricity and surface symmetry breaking, not bulk $d_{33}$. $\boldsymbol{\varepsilon_r}$ values are bulk/polycrystalline at ~1 kHz unless stated. Voc: best reported in the cited reference under optimized conditions. ME = magnetoelectric.

Several clear trends emerge from Table 1. First, the only TMOs with confirmed bulk piezoelectricity are ZnO and $BaTiO_3$ both operating as PENGs with moderate to high $d_{33}$. All other TMOs in this review are used primarily or exclusively as TENG materials, where the relevant material property is surface charge density (governed by triboelectric position) and dielectric constant (governing electrostatic induction), not $d_{33}$. Second, the TENGs reviewed here deliver from tens to several hundred volts (26-576 V), whereas the PENGs give ~1-46 V, reflecting the fundamental difference in operating voltage between the two conversion mechanisms. Third, the highest outputs come from engineered surfaces and interfaces rather than from the highest-$\varepsilon_r$ materials ($MnO_2$@CMP nanowires: 576 V; ZnO@MOP: 534 V peak-to-peak; $Zn_3V_2O_8$ phosphor: 515 V). This confirms that surface engineering, discussed in Section 3.2, is the dominant performance lever for TENG optimization across all TMO systems. [24]

The magnetoelectric $CoFe_2O_4$@$BaTiO_3$ composite occupies a unique position: it is the only material system in this review that enables energy harvesting from oscillating magnetic fields as well as from direct mechanical contact, expanding the harvesting domain to include AC magnetic environments such as wireless power transmission fields and inductive coupling zones. The emerging luminescent (ZVO) and electrochromic ($WO_3$) TMOs demonstrate that bifunctional materials where the triboelectric layer simultaneously performs another functional role represent an important future direction for multifunctional self-powered devices. The energy band alignment shown in Figure 13 further reveals that several TMO pairs ($TiO_2$/$Fe_2O_3$; ZnO/$SnO_2$) form type-II band alignments suitable for photocatalytic self-powered remediation devices, a direction as yet underexplored in the literature. [66,91,92]

**Table 2. Application benchmarking of TMO-based nanogenerators.**

| Device / Study | TMO | Mode | Voc / Isc | Powered System / Application | Ref(s) |
| --- | --- | --- | --- | --- | --- |
| TNC-TENG | $TiO_2$ nanotube coating | TENG | 220 V / N/R | Self-healing TENG; cathodic corrosion protection | [65] |
| POMs-$TiO_2$ TENG | $TiO_2$ nanoarray + POM | TENG | 26.2 V / 125.4 nA | Biomechanical energy harvesting | [48] |
| ALD-TiOx TENG | TiOx ALD on PTFE (500 cycles) | TENG | 16.6 V / 0.55 µA | Humidity-stable ambient harvesting | [49] |
| Virus-$BaTiO_3$ PENG | $BaTiO_3$ (M13 templated) | PENG | ~6 V / ~300 nA | Proof-of-concept bio-piezoelectric energy | [64] |
| BTEFO MF-HG | $(1-x)BaTiO_3$-$xErFeO_3$ / PDMS | PENG + TENG (multi-unit) | 320 V / 12 µA | Multi-source energy harvesting; self-powered magnetic-field detection | [4] |
| $BaTiO_3$/ATO PENG | $BaTiO_3$ NF + ATO | PENG | 46 V / 14.5 µA | Wearable charge-boosted PENG | [59] |
| ZnO NW TENG | ZnO NW array | TENG | 330 V / 10 µA | Portable electronics; directly lights >100 LEDs; charges 10 µF capacitor to 1 V in ~60 s | [44] |
| ZAZ PENG | ZnO films on Al foil (ZnO/Ag/ZnO sandwich) | PENG | 2.5 V (peak-to-peak) / N/R | Low-cost flexible PENG | [72] |
| ZnO@MOP PTENG | ZnO@MOP/PVP vs PFA | Piezo + TENG | 534 V (peak-to-peak) / N/R | Enhanced piezo-triboelectric harvesting | [51] |
| IOP CS-TENG | Iron oxide/polyaniline in PDMS | TENG | 93.86 V / N/R | Self-powered intrusion-detection sensor | [54] |
| Fe/Co MOF-PVDF TENG | Fe/Co MOF-PVDF nanofibers | TENG | 48 V / N/R | Self-powered sterilizing face mask | [55] |
| CNT-Fe/PPy TENG | Iron NP/CNT + PPy on eggshell membrane | TENG | 60 V / N/R | TENG with integrated supercapacitor | [81] |
| MTENG drug delivery | Magnet-assisted TENG (not TMO-based) | TENG | ~70 V (implanted) / N/R | Electrically triggered DOX release from red blood cells | [87] |
| $SnO_2$/PTFE TENG | $SnO_2$ NP/PTFE film | TENG | 19 V / N/R | Digital wristwatch; green LED array | [89] |
| $CoFe_2O_4$@$BaTiO_3$ C-TENG | Core-shell ME composite | TENG + ME | ~250 V / N/R | AC magnetic field harvesting; RF sensing | [66] |
| $MnO_2$@CMP TENG | $MnO_2$ nanowires with CMP shells | TENG | ~576 V / N/R | Spring-assisted TENG powering electronics | [88] |
| ZVO TENG | $Zn_3V_2O_8$ phosphor | TENG | 515 V / 178 µA | Luminescent TENG; dual energy-optical output | [91] |
| $WO_3$ TENG-SC | Gel-$WO_3$ supercapacitor | TENG + SC | N/R | Integrated wearable self-charging system | [92] |
| BTO-GQD TENG | $BaTiO_3$-graphene QD/PDMS composite | TENG | ~310 V / N/R; P~1.6 $W/m^2$ | Carbon-enhanced high-output TENG; self-powered sensor | [67] |
| BTO-P2VP TENG | P2VP@$BaTiO_3$ core-shell, double layer | TENG | 821 V / **73.56 µA** | Self-powered gas-sensing system | [98] |
| MXene/CuO TENG | MXene/MOF-derived CuO in PTFE latex | TENG | 810 V / 34 µA | Self-powered organ-like $NH_3$ sensor | [96] |
| Virus-$BaTiO_3$ PENG | $BaTiO_3$ via M13 phage template | PENG | ~6 V / ~300 nA | Fully implantable bio-piezoelectric proof-of-concept | [64] |
| $SrTiO_3$/PDMS TENG | $SrTiO_3$ NPs in PDMS film | TENG | ~130 V / ~1.4 µA | Flexible wearable TENG; anti-static coating | [63] |
| BNT-BZT TENG | BNT-BZT / ethylcellulose fibres | TENG | ~15 V / ~4 µA | Wearable fibrous TENG; IoT sensor-node power | [60] |
| CBTO PENG | $CaBi_4Ti_4O_{15}$/PDMS film | PENG | ~23 V / ~85nA | Lead-free layered-perovskite wearable PENG patch | [62] |
| $Fe_2O_3$/PVDF PENG | $Fe_2O_3$ NPs in electrospun PVDF | PENG | 1.39 V / N/R | Flexible piezoelectric harvester | [82] |
| BMFCO PENG | $BiMgFeCeO_6$/PDMS multiferroic film | PENG | ~17 V / ~38 nA | Lead-free multiferroic PENG; green energy harvesting | [105] |
| EVA-$BiFeO_3$ TENG | $BiFeO_3$ NPs in EVA polymer | TENG | ~45 V / 800 nA | Flexible lead-free multiferroic TENG; tactile sensor | [104] |
| $CoFe_2O_4$/PVDF PENG | $CoFe_2O_4$ NPs in PVDF film | PENG | ~9.51 V / 0.30 µA | Magneto-piezoelectric film; self-powered magnetic sensor | [106] |
| $V_2O_5$ Sliding TENG | $V_2O_5$ + carbon black composite | TENG (sliding) | 280 V / 6 µA | High-humidity-stable sliding TENG; self-powered sensor | [107] |
| $VZrO_2$ Woven TENG | $V_{0.7}Zr_{0.3}O_2$/Kevlar woven film | TENG | ~301 V / ~45.5 µA; P~1.37 $mW/cm^2$ | High-performance wearable textile TENG; body motion harvesting | [110] |
| NiO/PVDF TENG | NiO NPs (7 wt%) in PVDF film | TENG | ~252 V / N/R | Flexible wearable NiO-PVDF TENG; body energy harvesting | [108] |
| NiO-CuO/PVDF TENG | NiO-CuO (50:50) in PVDF film | TENG | ~408 V / ~10.2 µA | Binary-oxide high-output wearable TENG; self-powered patch | [94] |
| CuO/PAN PENG | CuO NPs in PAN nanofiber mat | PENG | ~5 V / ~0.17 µA | CuO-based flexible piezo nanogenerator; sustainable harvesting | [111] |
| $La_2CuMnO_6$/PPy-PVDF PENG | $La_2CuMnO_6$/polypyrrole-PVDF film | PENG | ~20 V / ~1.63 µA; P~14 $µW/cm^2$ | Double-perovskite PENG; wearable health monitoring | [109] |

Voc: open-circuit voltage; Isc: short-circuit current. Values are peak figures under optimal laboratory conditions. SC = supercapacitor; WBAN = wireless body-area network.

Table 2 highlights the breadth of real-world applications already demonstrated with TMO nanogenerators. $TiO_2$- and ZnO-based systems have been integrated with wireless sensor nodes and wearable patches, while $Fe_3O_4$ composites extend into drug delivery actuation. The most complex integration to date is the $WO_3$ TENG-supercapacitor (Table 2, [92]), which demonstrates store-and-release energy management with a single self-powered wearable unit. [92]

Figure 14 summarises these trends visually. The left panel shows that hydrothermal synthesis dominates the TMO nanogenerator literature (35%), owing to its ability to tailor nanostructure morphology in a single low-temperature aqueous step, followed by co-precipitation, solid-state sintering, spin coating, and electrospinning. The right panel reveals that Zn-based systems account for the majority of reported devices (55%), with Ti-based (25%) and Fe-based (10%) oxides forming the next tiers a distribution that broadly reflects the maturity of each material class rather than intrinsic performance limits.

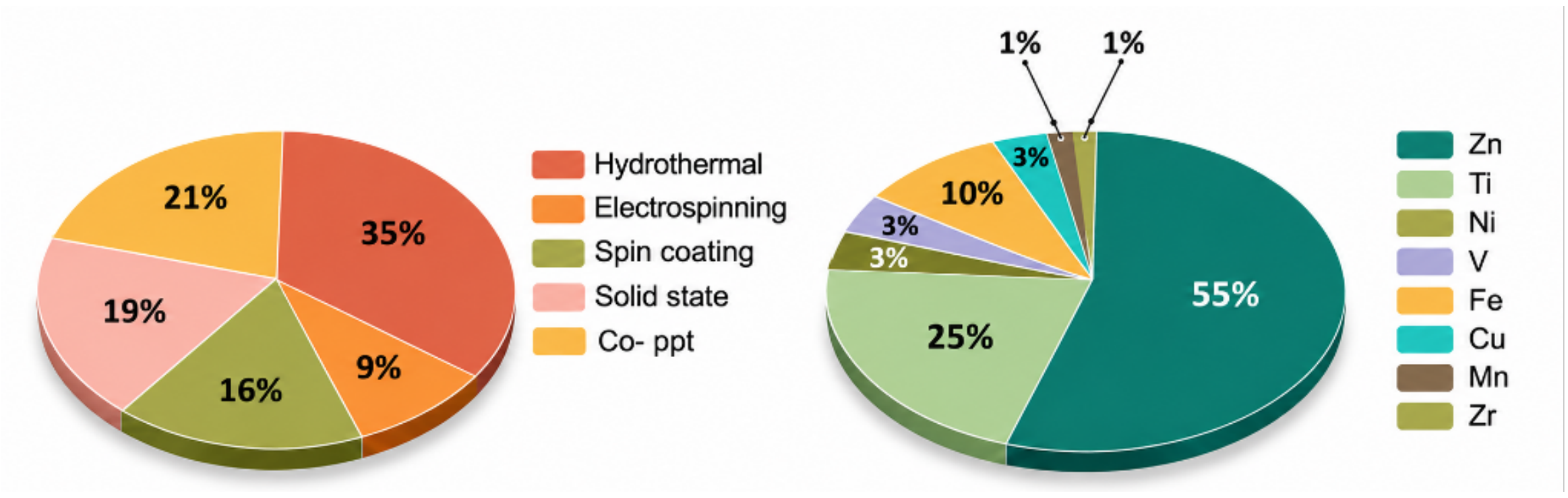

**Figure 14.** Distribution of (left) synthesis techniques and (right) transition metal elements reported for TMO-based nanogenerators, compiled from studies reviewed herein. Left synthesis methods: hydrothermal routes dominate (35%), reflecting the fine morphology control achievable in a single low-temperature step, followed by co-precipitation (21%), solid-state sintering (19%), spin coating (16%), and electrospinning (9%). Right TMO element distribution: Zn-based systems constitute the largest share of the literature (55%), followed by Ti-based (25%), Fe-based (10%), Cu-based (3%), V-based (3%), Ni-based (3%), Mn-based (1%), and Zr-based (1%) underscoring the dominance of Zn and Ti in the current nanogenerator TMO landscape and the emerging opportunity in the remaining transition metals.

**Table 3. Synthesis routes and morphology engineering for TMO nanogenerators.**

| TMO | Synthesis Method | Morphology | Key Processing Parameter | Effect on Output | Ref(s) |
|---|---|---|---|---|---|
| $TiO_2$ | Sol-gel + annealing | Compact / mesoporous film | Annealing temp (400-550 °C) | Higher T → anatase phase → increased $\varepsilon_r$ and triboelectric density | [48] |
| $TiO_2$ | ALD ($TiCl_4$ + $H_2O$) | Conformal thin film (nm-scale) | Number of ALD cycles (thickness) | Optimal 10-20 nm: humidity barrier without dielectric loss | [49] |
| ZnO | Hydrothermal ($ZnNO_3$ + HMTA) | Aligned NW array (1-10 µm) | Growth time & seed layer density | Longer growth → higher aspect ratio → improved piezo output | [44] |
| ZnO | RF magnetron sputtering | ZAZ thin film | Ar:$O_2$ ratio during deposition | $O_2$-rich plasma → preferred c-axis alignment → higher Voc | [72] |
| ZnO | MOF coating (ZIF-8) | ZnO@MOF core-shell NPs | MOF shell thickness | Thicker MOF → better humidity rejection; optimal ~100 nm | [51] |
| $BaTiO_3$ | Solvothermal (Ba acetate + TBOT) | Nanocubes / nanofibers | Solvent ratio (EtOH:$H_2O$) | Higher EtOH → cube morphology → higher piezo coefficient | [59] |
| $BaTiO_3$ | Electrospinning + calcination | Nanofibers in PVDF matrix | Calcination temp (700-900 °C) | 750 °C optimal: pure perovskite phase with minimal grain growth | [5] |
| $\alpha$-$Fe_2O_3$ | Hydrothermal ($FeCl_3$) | Rhombohedral NPs in PDMS | NP loading wt% in PDMS | 5-10 wt% optimal: higher loading increases $\varepsilon_r$ but reduces flexibility | [54,55] |
| $Fe_3O_4$ | Co-precipitation ($FeCl_2$ + $FeCl_3$) | Spherical NPs (10-20 nm) | $NH_3$ addition rate | Fast addition → smaller NPs → higher surface area → better tribo charge | [81] |
| $SnO_2$ | Hydrothermal ($SnCl_4$) | Hierarchical microspheres | pH of hydrothermal solution | pH 10-11 → smooth spheres; lower pH → rough surface → 2× Voc | [89,90] |
| $CoFe_2O_4$@$BaTiO_3$ | Two-step co-precipitation + sol-gel | Spinel core @ perovskite shell | Shell thickness / anneal sequence | Thinner $BaTiO_3$ shell → stronger ME coupling; anneal in $O_2$ | [66] |
| $WO_3$ | Hydrothermal ($Na_2WO_4$) | Hierarchical nanoflowers | HCl concentration | 0.5 M HCl → monoclinic $WO_3$; higher acid → $WO_3·H_2O$ impurity | [92] |
| $SrTiO_3$ | Hydrothermal ($Sr(OH)_2$ + $TiO_2$) | Cubic NPs (~50-100 nm) | Ba/Sr ratio and temperature | Pure cubic phase at ≥180 °C; sintering at 1250 °C achieves εr ~300 | [63] |
| $BaTiO_3$-GQD | Solvothermal BTO + GQD surface coating | BTO nanocubes with GQD shell | GQD loading (0.5-2.0 wt%) | 1.5 wt% GQD optimal: improved charge transfer and triboelectric density | [67] |
| $Bi_{0.5}Na_{0.5}TiO_3$ (BNT) | Solid-state sintering ($Bi_2O_3$ + $Na_2CO_3$ + $TiO_2$) | Dense ceramic pellets in PDMS matrix | Sintering temp (1100-1200 °C) | 1150 °C optimal: pure rhombohedral phase with $d_{33}$ ~73 pC/N | [60,61] |
| $CaBi_4Ti_4O_{15}$ (CBTO) | Sol-gel pyrolysis (Ca acetate + Bi nitrate + TBOT) | Layered platelet microstructure | Calcination temp (700-850 °C) | 800 °C: single Aurivillius phase; excess Bi compensates volatility | [62] |
| $\alpha$-$Fe_2O_3$/PVDF (PENG) | Hydrothermal ($FeCl_3$) + electrospinning | Rhombohedral NPs / NFs in β-PVDF | $Fe_2O_3$ content in PVDF (5-15 wt%) | 10 wt% optimal: maximises β-phase fraction and piezo output without brittleness | [82,103] |
| $BiFeO_3$ | Sol-gel (Bi nitrate + Fe nitrate + citric acid) | Rhombohedral NPs (~50 nm) in EVA/PDMS | Bi:Fe ratio and anneal atmosphere | Bi-rich (1.1:1) prevents $Bi_2O_3$ loss; anneal in $O_2$ → pure R3c phase | [104] |
| $CoFe_2O_4$/PVDF | Co-precipitation ($CoCl_2$ + $FeCl_3$) + casting | Spherical spinel NPs (~20 nm) in PVDF | Co:Fe molar ratio and poling field | 1:2 optimal; poling at 10 MV/m → enhanced remanent polarisation | [106] |
| $V_2O_5$ | Hydrothermal ($NH_4VO_3$ + $H_2O_2$) | Belt/nanosheet morphology + carbon black blending | $V_2O_5$ : CB mass ratio | 70:30 $V_2O_5$:CB optimal: balances conductivity and triboelectric charge density | [107] |
| $V_{0.7}Zr_{0.3}O_2$ | Sol-gel co-doping ($VO(acac)_2$ + $Zr(OPr)_4$) | Conformal film on woven Kevlar fibre | Zr doping fraction (0-50 at%) | 30 at% Zr suppresses $VO_2$ IMT while retaining high εr; maximises TENG output | [110] |
| NiO | Wet-chemical ($Ni(NO_3)_2$ + NaOH) + calcination | Cubic NPs (~10-20 nm) in PVDF | NiO loading (3-10 wt%) | 7 wt% optimal: highest β-phase PVDF content; excess NiO agglomerates reduce output | [108] |
| NiO-CuO/PVDF | Co-precipitation then solution casting | Binary-oxide NPs (NiO + CuO) in PVDF film | NiO:CuO ratio (25:75-75:25) | 50:50 NiO:CuO optimal: synergistic dielectric enhancement → 408 V | [94] |
| $La_2CuMnO_6$/PPy-PVDF | Sol-gel (La/Cu/Mn nitrates) + PPy coating | Double-perovskite NPs on conductive PPy-PVDF matrix | $La_2CuMnO_6$ loading (5-20 wt%) | 15 wt% optimal: maximises remnant polarisation; PPy layer improves charge collection | [109] |

ALD = atomic layer deposition; CVD = chemical vapour deposition; HT = hydrothermal; CBD = chemical bath deposition; NW = nanowire; NP = nanoparticle; NS = nanosheet; NR = nanorod. Key processing parameter is the single variable most strongly controlling morphology in the cited study.

Table 3 illustrates how synthesis route and morphology are inseparable from nanogenerator performance. Hydrothermal methods dominate for ZnO due to alignment control achievable in a single step, while ALD enables the conformal pinhole-free coatings essential for humidity passivation of $TiO_2$ surfaces [49]. The shift toward solution-processable precursor inks for $BaTiO_3$ and $SnO_2$ reflects the pressure to integrate TMO layers into roll-to-roll compatible fabrication flows. [49]

**Table 4. Stability and durability performance of TMO-based nanogenerators.**

| Device | TMO | Cycles Tested | Voc Retention | Frequency (Hz) | Test Condition | Ref(s) |
|---|---|---|---|---|---|---|
| TNC-TENG | $TiO_2$ NPs | N/R | N/R | N/R | Ambient lab conditions | [65] |
| ALD-TiOx TENG | TiOx on PTFE | N/R | Stable (qualitative) | N/R | 85% RH, 25 °C; passivated surface | [49] |
| ZnO NW TENG | ZnO NW array | N/R | Isc stable (qualitative) | 3.2 | Continuous ~40 min; press-release | [44] |
| ZAZ PENG | ZnO thin film | N/R | Stable output | Quasi-static | Indoor ambient; compressive loading | [72] |
| ZnO@MOP TENG | ZnO@MOF-PVP-PFA | N/R | Stable at 90% RH | N/R | High-humidity environment, 25 °C | [51] |
| $BaTiO_3$/ATO PENG | $BaTiO_3$ NF | N/R | N/R | N/R | Ambient; bending cycles | [59] |
| $\alpha$-$Fe_2O_3$/PVDF TENG | $\alpha$-$Fe_2O_3$ NPs | N/R | N/R | N/R | Wearable patch; finger tapping | [54,55] |
| CNT-$Fe_3O_4$/PPy TENG | $Fe_3O_4$ NPs + CNT/PPy | 6,000 | <5% variation† | 7 | Ambient; tapping mode | [81] |
| $SnO_2$ TENG | $SnO_2$ microspheres | N/R | Stable (qualitative) | N/R | Ambient; self-powered wristwatch demo | [89,90] |
| $CoFe_2O_4$@$BaTiO_3$ C-TENG | Core-shell ME | N/R | N/R | N/R | AC magnetic + mechanical actuation | [66] |
| ZVO TENG | $Zn_3V_2O_8$ phosphor | 4,000 | Stable PL + Voc | 3 | Ambient; PL spectra unchanged post-cycling | [91] |
| $WO_3$ TENG-SC | $WO_3$ nanoflowers | N/R | Stable (qualitative) | 5 | Wearable cycling; integrated SC charged | [92] |
| BTO-GQD TENG | $BaTiO_3$-GQD/PDMS | 8,000 | >85% | 3 | Ambient; periodic press-release; flexible bending | [67] |
| $SrTiO_3$/PDMS TENG | $SrTiO_3$ NPs in PDMS | 5,000 | Stable (qualitative) | 5 | Ambient lab; repetitive contact-separation mode | [63] |
| BNT-BZT TENG | Lead-free BNT-BZT/PDMS | 10,000 | >90% | 3 | Ambient; wearable arm-bending cycles | [60,61] |
| $Fe_2O_3$/PVDF PENG | $\alpha$-$Fe_2O_3$ in $\beta$-PVDF nanofiber | N/R | Stable (qualitative) | Quasi-static | Flexible bending; compressive loading; ambient RH | [82,103] |
| EVA-$BiFeO_3$ TENG | $BiFeO_3$ NPs in EVA | N/R | Stable (qualitative) | N/R | Ambient; flexible contact mode; tactile sensing demo | [104] |
| $CoFe_2O_4$/PVDF PENG | $CoFe_2O_4$ in PVDF | N/R | Stable output | Quasi-static | Compressive bending; ambient; magneto-piezo coupling tested | [106] |
| $V_2O_5$+CB STENG | $V_2O_5$/carbon black | N/R | Stable (qualitative) | N/R | Sliding mode; ambient; humidity-stable surface charge | [107] |
| NiO-CuO/PVDF TENG | NiO-CuO (50:50) in PVDF | 5,000 | >88% | 5 | Wearable; ambient; finger-tapping; bending fatigue | [94] |
| $La_2CuMnO_6$/PPy-PVDF PENG | $La_2CuMnO_6$/PPy-PVDF | N/R | Stable (qualitative) | Quasi-static | Body motion; wearable health monitoring demo; ambient RH | [109] |

† Retention reported as < 5% variation from initial Voc. N/R = not reported in the cited study. RH = relative humidity; RT = room temperature.

Table 4 reveals a critical gap in the field: the longest cycling tests reported for TMO nanogenerators remain below 10,000 cycles, far short of the millions of cycles required for practical long-term deployment. Only the CNT-$Fe_3O_4$/PPy device [81] and the ZVO TENG [91] provide both cycle count and quantified retention data. Standardised accelerated aging protocols combining humidity cycling, elevated temperature, and mechanical loading are urgently needed to provide meaningful durability comparisons across materials systems. [81,91]

**Table 5. Figures of merit for TMO-based nanogenerators.**

| TMO | Device Mode | Power Density ($mW/cm^2$) | Efficiency (%) | Cost/Availability† | Best Ref(s) |
|---|---|---|---|---|---|
| ZnO | TENG | ~0.30 (NW TENG) | N/R | Low (earth-abundant) | [44] |
| $BaTiO_3$ | PENG | ~ 0.00489 (NF/ATO) | ~20-30 | Med (Ba/Ti precursors) | [59] |
| **$Bi_4Ti_3O_{12}$** (nanosheet) | PENG | ~0.00006 | ~15-25 | Med (hydrothermal) | [5] |
| **$Fe_3O_4$** | TENG | ~ 0.00194 (NP/PDMS) | N/R | Low (Fe precursors) | [54] |
| $Fe_3O_4$ | TENG | ~0.006 (CNT/PPy) | N/R | Low (co-precipitation) | [81] |
| $MnO_2$ | TENG | ~1.31 ($MnO_2$@CMP NW) | N/R | Low (commodity oxide) | [88] |
| $SnO_2$ (for microspheres) | TENG | ~0.0000656 | N/R | Low (Sn precursor) | [90] |
| $CoFe_2O_4$@$BaTiO_3$ | TENG + EMG | ~1.86 (combined) | N/R | High (2-step synthesis) | [66] |
| $Zn_3V_2O_8$ | TENG | ~0.69 (6.9 $W/m^2$) | N/R | Med ($V_2O_5$ precursor) | [91] |

† Power density normalised to active device area; values from cited references under stated conditions. ‡ Energy conversion efficiency defined as electrical output power / input mechanical power where reported; "N/R" where not reported. § Cost/availability tier: Low = earth-abundant, commodity; Med = moderate processing cost; High = speciality precursors or complex multi-step synthesis.

Table 5 synthesizes the key figures of merit that determine technological viability. $TiO_2$ and ZnO lead on cost-performance ratio, combining earth-abundant, low-cost precursors with the highest reported power densities among TENG and PENG systems, respectively. $BaTiO_3$ occupies the highest efficiency tier for piezoelectric conversion but at greater materials and synthesis cost. The emerging $CoFe_2O_4$@$BaTiO_3$ composite achieves competitive power density despite its multi-step core-shell synthesis, justified by its unique dual mechanical-magnetic harvesting capability [66]. Together, Tables 1-5 provide a comprehensive decision framework for selecting TMO materials and device architectures for specific energy-harvesting applications. [66]

# 9. Challenges and Future Perspectives

## 9.1. Output Power Management and Impedance Matching

Despite impressive advances in open-circuit voltage and short-circuit current, the practical utility of TMO nanogenerators depends critically on the efficiency with which harvested charge can be delivered to useful loads. A persistent challenge is the impedance mismatch between the high-impedance generator (typically 1-100 MΩ) and low-impedance electronic loads (< 1 kΩ). This subsection examines the fundamental circuit-level challenge and the power management strategies that have been developed to bridge this gap.

Power management circuits (PMCs) employing switched-capacitor networks, inductor-based boost converters, or transformer-based impedance transformers are required to maximize power transfer efficiency. Synchronous electric charge extraction (SECE) and pre-biasing circuits have achieved 50-80% power conversion efficiency for PENG and TENG sources [112]. The maximum power transfer theorem dictates Ropt = Zdevice at the operating frequency; for TENGs this is typically 10-100 MΩ, while for PENGs it is determined by 1/(ωCdevice). Miniaturized, low-quiescent-current implementations remain an open design challenge for fully integrated self-powered systems. [2,8,112]

## 9.2. Humidity and Environmental Stability

For TMO-based nanogenerators to be deployed in real-world environments on the human body, in outdoor sensor nodes, or in marine settings they must maintain stable performance under conditions of variable humidity, temperature, and mechanical fatigue. Humidity in particular poses a formidable challenge: water vapor adsorption on ZnO and $TiO_2$ surfaces creates hydrated ionic layers that reduce surface charge retention time from hours to minutes.

Strategies to address humidity degradation include: (i) ALD passivation with TiOx, $Al_2O_3$, or $SiO_2$ barrier layers [49]; (ii) superhydrophobic surface coatings (contact angle > 150°) [50]; (iii) MOF encapsulation of TMO nanoparticles [51]; and (iv) sealed, desiccated packaging for demanding deployments. Field-deployable TMO TENGs must demonstrate stability over > 6 months at 60-90% RH, which has not yet been systematically documented in the literature a clear gap for future standardized testing. [49-51,113]

## 9.3. Scalable Manufacturing

A recurring gap between nanogenerator research and commercial deployment is the absence of scalable, reproducible fabrication routes. While individual laboratory devices regularly demonstrate impressive output metrics, transitioning to processes capable of producing consistent, defect-free devices at scale involves materials engineering and process integration challenges that the field is only beginning to address.

Roll-to-roll (R2R) processing at speeds > 1 m/min has been demonstrated for PVDF piezoelectric films, but incorporation of hydrothermally grown ZnO or $TiO_2$ nanostructures which typically require elevated temperature and aqueous processing into a continuous web process remains a significant engineering challenge. Solution-processed TMO precursor inks that form piezoelectric phases upon low-temperature annealing (< 150 °C) are a promising direction for R2R integration [114,115].

## 9.4. Biocompatibility and Implantable Devices

The vision of self-powered implantable biomedical devices pacemakers, neural stimulators, and biosensors driven entirely by body motion is among the most compelling long-term goals of the nanogenerator field. Realizing this vision requires not only adequate power output but also rigorous demonstration of biocompatibility, non-toxicity, and in vivo stability over clinically relevant timescales. TMOs vary considerably in their biological safety profiles, and a careful assessment of each material system is essential before in vivo deployment.

$TiO_2$ is FDA-approved for food-contact and biomedical applications and is the most biologically inert TMO reviewed here, making $TiO_2$-containing PENGs the most promising for implantable scenarios. ZnO releases $Zn^{2+}$ above a cytotoxic threshold (~1 ppm in culture media); surface coatings with PEG or $SiO_2$ shells are required for in vivo deployment. $Fe_3O_4$ nanoparticles have a history of clinical use as MRI contrast agents, which makes $Fe_3O_4$-based TENG composites attractive candidates for implantable devices, although their long-term biocompatibility in TENG form has yet to be tested. [49]

## 9.5. Future Directions

Looking beyond the challenges outlined above, the future of TMO-based nanogenerators is shaped by several emerging research directions that are already showing early promise and are likely to define the next generation of self-powered devices.

First, machine-learning-guided materials discovery can accelerate the identification of TMO compositions and nanostructure morphologies with optimized combinations of $d_{33}$, dielectric constant, mechanical compliance, and environmental stability properties that are difficult to optimize simultaneously by conventional trial-and-error synthesis. Second, neuromorphic devices based on ferroelectric TMO ($BaTiO_3$, $HfO_2$) memristors integrated with PENGs could enable self-powered artificial synapses for edge-AI applications. Third, ocean wave energy harvesting using networked TENG arrays deployed in buoy systems represents a GW-scale renewable energy opportunity that has only begun to be explored with TMO-based generators [116,117]. Finally, bifunctional TMO architectures where the triboelectric layer simultaneously performs photocatalysis ($TiO_2$, ZnO) or water purification or antibacterial action under TENG-generated reactive oxygen species may create dual-purpose environmental remediation devices powered entirely by ambient mechanical energy. [2,91,116-118]

## 10. Conclusions

This review has presented a systematic and comprehensive analysis of transition metal oxide-based piezoelectric and triboelectric nanogenerators, organized around a new cross-cutting materials engineering framework that unifies design principles across all TMO systems before addressing individual materials. The framework nanostructure morphology control, surface functionalization, polymer-oxide composite design, and domain engineering provides a transferable set of tools that apply whether the target material is ZnO, $TiO_2$, $BaTiO_3$, iron oxide, or an emerging oxide such as ZVO or $WO_3$.

The schematic illustrations of PENG and TENG working principles (Figure 1), device architectures (Figure 2), crystal structures (Figure 3), and the comparative energy band diagram (Figure 13) together provide a self-contained reference for understanding and comparing the fundamental physics and materials requirements of the nanogenerator families covered in this review. The comparative table (Table 1) consolidates verified materials parameters and device metrics for all discussed TMO systems and reveals two key trends: (i) only ZnO and $BaTiO_3$ support bulk piezoelectricity among the reviewed TMOs, with all others serving as TENG materials; and (ii) TENG peak Voc consistently exceeds PENG Voc across TMO systems, with surface engineering being the dominant performance lever. Iron oxide composites uniquely extend the application space to magnetically actuated drug delivery. Luminescent (ZVO) and electrochromic-capacitive ($WO_3$) TMOs demonstrate that bifunctional materials where the triboelectric layer simultaneously performs another functional role are an important future direction for multifunctional self-powered devices.

With continued advances in materials synthesis, surface engineering, and power electronics, TMO-based nanogenerators are on a clear trajectory toward real-world deployment in wearable healthcare monitoring, structural damage sensing, distributed IoT infrastructure, and ocean energy harvesting. The cross-cutting materials engineering framework and the comparative device metrics presented in this review are intended to provide the research community with a practical reference for designing the next generation of high-performance, environmentally stable TMO nanogenerators.

---

## Acknowledgement

S.C. acknowledges the Department of Science and Technology, India (grant DST TAR/2022/000621).

## Conflict of Interest

The authors declare that they have no known competing financial interests or personal relationships that could have appeared to influence the work reported in this paper.

## Data Availability Statement

No new data were generated or analyzed in support of this research. All data discussed are drawn from the published literature cited herein.